\documentclass[a4paper,fleqn]{cas-sc}
\usepackage[numbers,sort&compress]{natbib}
\usepackage{amsmath,amssymb,booktabs,xcolor}
\usepackage{needspace}
\usepackage[no-math]{fontspec}
\makeatletter\@fleqnfalse\makeatother
\ExplSyntaxOn
\cs_set:Npn \__first_footerline: {}
\ExplSyntaxOff
\newcommand{\added}[1]{#1}
\ExplSyntaxOn
\cs_new_eq:NN \__paper_original_printorcid: \printorcid
\RenewDocumentCommand \printorcid {} {
  \seq_if_empty:NF \g_stm_orcid_seq { \__paper_original_printorcid: }
}
\ExplSyntaxOff
\begin{document}
\let\WriteBookmarks\relax
\shorttitle{BBML framework for linear elastic and piezoelectric cracks}
\shortauthors{P. Zhang et al.}
\title[mode=title]{A Boundary-integral-based Machine Learning Framework for Piezoelectric Cracks with Frictional Contact}
\author[1]{Peijun Zhang}
\cormark[1]
\ead{peijun.zhang@uni-siegen.de}

\author[2]{Yan Gu}
\cormark[1]
\ead{guyan@nbu.edu.cn}

\author[3]{Wenzhen Qu}

\author[4]{Mei Yu}

\author[1,2]{Chuanzeng Zhang}
\cormark[1]
\ead{c.zhang@uni-siegen.de}

\affiliation[1]{organization={Department of Civil Engineering, University of Siegen},
  addressline={Paul-Bonatz-Str. 9--11},
  city={Siegen},
  postcode={57076},
  country={Germany}}
\affiliation[2]{organization={Faculty of Mechanical Engineering and Mechanics, Ningbo University},
  city={Ningbo},
  postcode={315211},
  country={China}}
\affiliation[3]{organization={School of Mathematics and Statistics, Qingdao University},
  city={Qingdao},
  postcode={266071},
  country={China}}
\affiliation[4]{organization={Institute for Theoretical Physics, TU Dresden},
  city={Dresden},
  postcode={01062},
  country={Germany}}
\cortext[cor1]{Corresponding authors.}
\begin{abstract}
	A single-domain boundary-integral-based machine learning (BBML)
	formulation is developed for two-dimensional cracks in linear elastic
	and piezoelectric solids. Neural networks represent unknown boundary
	quantities and are trained using displacement boundary integral
	equations on the external boundary and traction boundary integral
	equations on one crack-face. The crack is represented by extended
	crack-opening displacements (ECODs). Crack-tip neural networks
	(CTNNs) embed their square-root near-tip behavior, and the leading
	coefficients are used to extract stress intensity factors (SIFs)
	and the electric displacement intensity factor (EDIF).
	Unilateral contact and Coulomb friction, together with impermeable,
	permeable, and semipermeable electric crack-face conditions, are
	incorporated into the training objective. A pressurized-hole benchmark
	is used to select the boundary evaluation strategy. Subsequent
	elastic and piezoelectric crack examples cover straight, inclined,
	and curved geometries under mechanical and electric loading.
	The computed crack openings and fracture parameters agree well
	with the corresponding reference solutions, while the formulation
	captures the effects of crack-face contact, friction, and electric
	transmission.
\end{abstract}

\maketitle

\section{Introduction}

Crack analysis is a fundamental topic in solid mechanics because cracks generate singular stress fields near their tips and may control the failure of engineering structures~\cite{gross2006fracture,suo1992fracture,wang1999fracture,williams1952stress}. Accurate numerical simulation of cracked solids is therefore essential for evaluating fracture behavior and structural integrity. This issue is especially important for piezoelectric materials, which are generally brittle and susceptible to fracture~\cite{xu2001theoretical,mcmeeking2001towards}. Under combined electromechanical loading, these materials may experience mechanical failure, dielectric breakdown, or an interaction between the two~\cite{xu2001theoretical,mcmeeking2001towards}.

Piezoelectric crack analysis is more complex than purely elastic crack analysis because the mechanical and electric fields are coupled. The near-tip response involves stresses, displacements, electric potential, and electric displacements~\cite{suo1992fracture,pak1990crack,pan1997BEM}. Consequently, the electric boundary conditions prescribed on the crack-faces are a key modeling consideration. Previous studies have shown that these conditions can significantly affect the electroelastic fields and the resulting fracture parameters~\cite{wang2002piezoelectric,jena2021new,jena2023xfem,jena2022numerical,sladek2012semi}.

Crack-face contact introduces a further difficulty. Under compression or mixed loading, the crack-faces may close, and the numerical model must prevent their interpenetration~\cite{liu1992two}. For piezoelectric cracks, the mechanical opening state also affects the appropriate electric crack-face condition. A numerical treatment of such problems must therefore account for both mechanical contact and electric transmission across the crack~\cite{rodriguez2019crack}.

Analytical solutions are available only for limited crack geometries and loading conditions, making numerical methods necessary for more general problems. The finite element method and its enriched extensions can represent crack surfaces and near-tip fields; enrichment also allows changing crack geometries to be treated without remeshing~\cite{belytschko1999elastic,moes1999finite,fries2010extended}. The boundary element method (BEM) offers a boundary-only formulation in which the external boundary and crack-faces are discretized~\cite{zhang2002hypersingular,garcia2007BEM,garcia2008anisotropic_cracks,garcia20082,wunsche2009BEM,lei2015BEM,gu2020BEM}. Boundary element formulations have been developed for piezoelectric crack analysis, including two-dimensional cracks~\cite{groh20032d} and fatigue cracks treated with a single-domain approach~\cite{lei2019fatigue}.

A difficulty in boundary element crack analysis is that applying the same direct displacement boundary integral equation (DBIE) on both coincident crack-faces can lead to a singular or ill-conditioned system~\cite{aliabadi2002boundary}. Single-domain formulations address this difficulty by applying a traction boundary integral equation (TBIE) on one crack-face and describing the crack through its opening displacement~\cite{saez1995hypersingular,dominguez2003hypersingular}. For anisotropic and piezoelectric solids, this approach can be expressed using generalized mechanical--electric variables, with the DBIE applied on the external boundary and the TBIE applied on one crack-face~\cite{pan1999piezoBEM,garcia20082}.

Neural-network-based methods provide another route for solving mechanics problems. Physics-informed neural networks (PINNs) incorporate governing equations and boundary conditions into the training objective~\cite{raissi2019PINN,karniadakis2021PINN,cuomo2022PINN}. They have been investigated for inversion, surrogate modeling, and the solution of solid mechanics problems~\cite{haghighat2021physics,bai2023PINN_solid,roy2023deep,wang2023PINN_solid}. For fracture analysis, PINNs have been combined with phase-field models~\cite{goswami2020PINN_FM}, enriched with crack-tip fields for elastic and bimaterial interface cracks~\cite{gu2023PINN_FM,gu2024PINN_FM}, and modified to represent displacement discontinuities~\cite{zhao2025PINN_FM}.

Boundary-integral-based neural network methods instead represent unknown boundary quantities with NNs and train them by minimizing BIE residuals. Sun et al.~\cite{sun2023binn} developed a boundary-integral type NN for potential and elastostatic problems. Zhang et al.~\cite{zhang2024boundary} extended this approach to two-dimensional elastostatic and piezoelectric boundary-value problems. Related formulations have also been applied to acoustic radiation and scattering~\cite{qu2024boundary} and to acoustic predictions from noisy boundary data~\cite{schmid2025boundary}. Because the governing equations are enforced through BIEs, training can be carried out on the boundary without evaluating PDE residuals throughout the domain.

The present work combines boundary-integral-based machine learning with a single-domain DBIE--TBIE formulation for elastic and piezoelectric cracks. Unknown boundary fields are represented by NNs, while the crack is described using extended crack-opening displacements (ECODs). Near each crack-tip, a COD-based crack-tip neural network (CTNN) incorporates the square-root opening behavior into the boundary representation, allowing fracture parameters to be extracted from its leading coefficients. Mechanical contact, friction, and electric crack-face conditions are incorporated into the training loss so that the crack-face response can be determined as part of the solution.

\section{Governing fields and boundary representation}
\label{sec:governing}

In the absence of body forces and free volume charge, a two-dimensional piezoelectric solid satisfies mechanical equilibrium and Gauss' law. The strain and electric field follow from the mechanical displacement $u_i$ and potential $\phi$. Elasticity is obtained by suppressing the electric variables and piezoelectric coupling.
\begin{align}
  \sigma_{ij,j}=0,\qquad D_{i,i}=0,\qquad
  \varepsilon_{ij}=\tfrac12(u_{i,j}+u_{j,i}),\qquad E_i=-\phi_{,i}.
  \label{eq:basic_governing}
\end{align}
For a transversely isotropic material under plane strain, the constitutive law used in the piezoelectric examples is given by
\begin{equation}
	\begin{bmatrix}
		\sigma_x \\
		\sigma_y \\
		\tau_{xy} \\
		D_x \\
		D_y
	\end{bmatrix}
	=
\begin{bmatrix}
	c_{11} & c_{13} & 0 & 0 & -e_{31} \\
	c_{13} & c_{33} & 0 & 0 & -e_{33} \\
	0 & 0 & c_{44} & -e_{15} & 0 \\
	0 & 0 & e_{15} & \kappa_{11} & 0 \\
	e_{31} & e_{33} & 0 & 0 & \kappa_{33}
\end{bmatrix}
	\begin{bmatrix}
		\varepsilon_x \\
		\varepsilon_y \\
		\gamma_{xy} \\
		E_x \\
		E_y
	\end{bmatrix},
	\label{eq:piezo_matrix}
\end{equation}

\subsection{Generalized displacement and traction boundary integral equations}
\label{subsec:BIE_piezo}

For two-dimensional linear piezoelectricity, the boundary integral formulation is expressed using generalized mechanical--electric variables~\cite{pan1999piezoBEM,saez1995hypersingular,rodriguez2019crack}. The generalized displacement and traction vectors are defined as
\begin{equation}
	\mathbf{u}=
	\begin{bmatrix}
		u_1\\
		u_2\\
		\phi
	\end{bmatrix},
	\qquad
	\mathbf{t}=
	\begin{bmatrix}
		t_1\\
		t_2\\
		D_n
	\end{bmatrix},
	\label{eq:generalized_up_piezo}
\end{equation}
where $u_1$ and $u_2$ are mechanical displacements, $\phi$ is the electric potential, $t_1$ and $t_2$ are mechanical tractions, and $D_n=D_iN_i$ is the outward normal electric displacement. Thus, $u_3=\phi$ and $t_3=D_n$. Uppercase indices $I,J,K,R=1,2,3$ denote generalized mechanical--electric components, whereas lowercase indices $i,j,k,l,m=1,2$ denote spatial components. Repeated indices are summed unless otherwise stated. The associated $3\times3$ fundamental-solution matrices retain both mechanical and electric responses and their coupling.

\subsubsection{Generalized displacement boundary integral equation}
\label{subsec:DBIE_piezo}

Let $\boldsymbol{\xi}$ be a source point in the domain $\Omega$, $\mathbf{x}$ an integration point on its boundary $\Gamma$, and $\mathbf N(\mathbf{x})$ the outward unit normal. In the absence of body forces and free volume charge, generalized Betti reciprocity gives the interior representation~\cite{pan1999piezoBEM,garcia2005anisotropic}
\begin{equation}
	u_I(\boldsymbol{\xi})=
	\int_{\Gamma}u_{IJ}^{\ast}(\mathbf{x},\boldsymbol{\xi})t_J(\mathbf{x})\,\mathrm{d}\Gamma(\mathbf{x})
	-\int_{\Gamma}t_{IJ}^{\ast}(\mathbf{x},\boldsymbol{\xi})u_J(\mathbf{x})\,\mathrm{d}\Gamma(\mathbf{x}),
	\qquad \boldsymbol{\xi}\in\Omega.
	\label{eq:generalized_somigliana_interior}
\end{equation}
The first integral is generated by the generalized traction and the second by the generalized displacement. Taking the interior limit as $\boldsymbol{\xi}$ approaches $\Gamma$ gives the displacement boundary integral equation (DBIE) at a boundary collocation point~\cite{pan1999piezoBEM,garcia2005anisotropic,rodriguez2019crack}:
\begin{equation}
	c_{IJ}(\boldsymbol{\xi})u_J(\boldsymbol{\xi})
	+
	\operatorname{p.v.}
	\int_{\Gamma}
	t_{IJ}^{\ast}(\mathbf{x},\boldsymbol{\xi})
	u_J(\mathbf{x})
	\,\mathrm{d}\Gamma(\mathbf{x})
	=
	\int_{\Gamma}
	u_{IJ}^{\ast}(\mathbf{x},\boldsymbol{\xi})
	t_J(\mathbf{x})
	\,\mathrm{d}\Gamma(\mathbf{x}).
	\label{eq:DBIE_piezo}
\end{equation}
Here, $u_{IJ}^{\ast}$ and $t_{IJ}^{\ast}$ denote the generalized displacement and traction fundamental solutions, respectively. The index $I$ specifies the unit generalized point load applied at $\boldsymbol{\xi}$, and $J$ denotes the response component at $\mathbf{x}$. The generalized point load represents a mechanical point force for $I=1,2$ and an electric point source for $I=3$. The free-term coefficient $c_{IJ}(\boldsymbol{\xi})$ is determined by the boundary limiting process. For a smooth boundary point, it reduces to $c_{IJ}(\boldsymbol{\xi})=\tfrac{1}{2}\delta_{IJ}$, where $\delta_{IJ}$ is the Kronecker delta.

To evaluate the DBIE, the generalized fundamental solutions are constructed from the characteristic roots and auxiliary material matrices. The following three-component representation follows the anisotropic piezoelectric formulation of Pan~\cite{pan1999piezoBEM}.

For a 2D anisotropic piezoelectric medium, the complex coordinates associated with the characteristic roots $\mu_M$ are defined as~\cite{garcia2005anisotropic}
\begin{equation}
	z_M(\mathbf{x})=x_1+\mu_M x_2,
	\qquad
	z_M(\boldsymbol{\xi})=\xi_1+\mu_M\xi_2,
	\qquad M=1,2,3,
	\label{eq:complex_coordinate_piezo}
\end{equation}
The three characteristic roots with positive imaginary parts satisfy~\cite{garcia2005anisotropic}
\begin{equation}
	\det\left[
	C_{1IJ1}
	+(C_{1IJ2}+C_{2IJ1})\mu_M
	+C_{2IJ2}\mu_M^2
	\right]=0,
	\label{eq:piezo_characteristic_equation}
\end{equation}
where $C_{iIJk}$ denotes the extended piezoelectricity tensor. These material-dependent roots define the fundamental solutions; they are distinct from crack-tip singular exponents.

For each root $\mu_M$, the corresponding column of the matrix $\mathbf{A}$ satisfies~\cite{garcia2005anisotropic}
\begin{equation}
	\left[
	C_{1IJ1}
	+(C_{1IJ2}+C_{2IJ1})\mu_M
	+C_{2IJ2}\mu_M^2
	\right]A_{JM}=0,
	\qquad M=1,2,3,
	\label{eq:A_eigenvector}
\end{equation}
with no summation over $M$. The matrix $\mathbf{L}$ is then defined by~\cite{garcia2005anisotropic}
\begin{equation}
	L_{IM}
	=
	\sum_{R=1}^{3}
	(C_{2IR1}+C_{2IR2}\mu_M)A_{RM},
	\qquad M=1,2,3.
	\label{eq:L_matrix}
\end{equation}
Introducing~\cite{garcia2005anisotropic}
\begin{equation}
	\mathbf{B}
	=
	\mathrm{i}\mathbf{A}\mathbf{L}^{-1},
	\qquad
	\mathbf{H}
	=
	\mathbf{A}^{-1}
	\left(
	\mathbf{B}^{-1}
	+\overline{\mathbf{B}}^{-1}
	\right)^{-1},
	\label{eq:H_matrix}
\end{equation}
where $\mathrm{i}=\sqrt{-1}$ and the overbar denotes complex conjugation, the generalized displacement fundamental solution for an infinite piezoelectric plane is~\cite{garcia2005anisotropic}
\begin{equation}
	u_{IJ}^{\ast}(\mathbf{x},\boldsymbol{\xi})
	=
	-\frac{1}{\pi}
	\operatorname{Re}\left[
	\sum_{M=1}^{3}
	A_{JM}H_{MI}
	\ln\left(
	z_M(\mathbf{x})-z_M(\boldsymbol{\xi})
	\right)
	\right],
	\label{eq:fundamental_displacement_piezo}
\end{equation}
and the corresponding generalized traction fundamental solution is given by~\cite{garcia2005anisotropic}
\begin{equation}
	t_{IJ}^{\ast}(\mathbf{x},\boldsymbol{\xi})
	=
	\frac{1}{\pi}
	\operatorname{Re}\left[
	\sum_{M=1}^{3}
	L_{JM}H_{MI}
	\frac{
		\mu_M N_1(\mathbf{x})-N_2(\mathbf{x})
	}{
		z_M(\mathbf{x})-z_M(\boldsymbol{\xi})
	}
	\right].
	\label{eq:fundamental_traction_piezo}
\end{equation}
Here, the outward normal $\mathbf N(\mathbf{x})$ is evaluated at the integration point, and the superscript $(\cdot)^{\ast}$ denotes a fundamental solution associated with a unit generalized point load. The matrix $\mathbf F=2\operatorname{Re}(\mathbf B)$ will also be used later to express analytical crack-opening fields.

For $r=|\mathbf{x}-\boldsymbol{\xi}|\to0$, the generic two-dimensional kernel orders are
\begin{equation}
	u_{IJ}^{\ast}=O(|\ln r|),\qquad t_{IJ}^{\ast}=O(r^{-1}).
	\label{eq:generalized_dbie_kernel_orders}
\end{equation}
The term containing $u_{IJ}^{\ast}$ involves a weakly singular integral, while that containing $t_{IJ}^{\ast}$ generally requires a Cauchy principal-value interpretation owing to its strong singularity. Material anisotropy and electromechanical coupling affect the coefficients and directional dependence of the kernels while preserving these generic singularity orders. For an interior source point separated from the boundary, both integrals in Eq.~\eqref{eq:generalized_somigliana_interior} are regular. These kernel singularities arise in the boundary limit and are distinct from the physical crack-tip singularity.

\subsubsection{Generalized traction boundary integral equation}
\label{subsec:TBIE_piezo}

The traction boundary integral equation (TBIE) is obtained by applying the generalized traction operator at the source point to Eq.~\eqref{eq:generalized_somigliana_interior} and then taking the boundary limit~\cite{pan1999piezoBEM,rodriguez2019crack,garcia2005anisotropic}. In terms of the extended constitutive tensor $C_{mIKl}$, the source-point operator and derivative kernels are
\begin{align}
	\mathcal T_I^{\boldsymbol{\xi}}[\mathbf v]
	&=N_m(\boldsymbol{\xi})C_{mIKl}\frac{\partial v_K}{\partial\xi_l},
	\label{eq:generalized_traction_operator}\\
	d_{mIJ}^{\ast}
	&=C_{mIKl}\frac{\partial u_{KJ}^{\ast}}{\partial\xi_l},\qquad
	s_{mIJ}^{\ast}
	=C_{mIKl}\frac{\partial t_{KJ}^{\ast}}{\partial\xi_l}.
	\label{eq:generalized_tbie_kernels}
\end{align}
At a smooth boundary source point, the resulting TBIE is
\begin{equation}
	\begin{aligned}
		\frac{1}{2}t_I(\boldsymbol{\xi})
		&+N_m(\boldsymbol{\xi})\operatorname{f.p.}\int_{\Gamma}
		s_{mIJ}^{\ast}(\mathbf{x},\boldsymbol{\xi})u_J(\mathbf{x})\,\mathrm{d}\Gamma(\mathbf{x})\\
		&=N_m(\boldsymbol{\xi})\operatorname{p.v.}\int_{\Gamma}
		d_{mIJ}^{\ast}(\mathbf{x},\boldsymbol{\xi})t_J(\mathbf{x})\,\mathrm{d}\Gamma(\mathbf{x}).
	\end{aligned}
	\label{eq:TBIE_piezo_general}
\end{equation}
Here $\mathbf N(\boldsymbol{\xi})$ is the outward normal at the source point.

The required derivatives of the fundamental solutions follow directly from Eqs.~\eqref{eq:fundamental_displacement_piezo} and~\eqref{eq:fundamental_traction_piezo}. For the derivatives of the displacement fundamental solution, one obtains~\cite{garcia2005anisotropic, garcia20082}
\begin{equation}
	\frac{\partial u_{IJ}^{\ast}}{\partial\xi_k}
	=
	\frac{1}{\pi}
	\operatorname{Re}\left[
	\sum_{M=1}^{3}
	A_{JM}H_{MI}
	\frac{
		\delta_{k1}+\mu_M\delta_{k2}
	}{
		z_M(\mathbf{x})-z_M(\boldsymbol{\xi})
	}
	\right],
	\label{eq:du_fundamental_derivative}
\end{equation}
whereas differentiation of the traction fundamental solution gives~\cite{garcia2005anisotropic, garcia20082}
\begin{equation}
	\frac{\partial t_{IJ}^{\ast}}{\partial\xi_k}
	=
	\frac{1}{\pi}
	\operatorname{Re}\left[
	\sum_{M=1}^{3}
	L_{JM}H_{MI}
	\bigl(
	\mu_M N_1(\mathbf{x})-N_2(\mathbf{x})
	\bigr)
	\frac{
		\delta_{k1}+\mu_M\delta_{k2}
	}{
		\left[
		z_M(\mathbf{x})-z_M(\boldsymbol{\xi})
		\right]^2
	}
	\right].
	\label{eq:dp_fundamental_derivative}
\end{equation}
Here, $\delta_{ki}$ is the Kronecker delta, and the derivatives are taken at fixed $\mathbf{x}$ and $\mathbf{N}(\mathbf{x})$.

The corresponding two-dimensional traction-kernel orders are
\begin{equation}
	d_{mIJ}^{\ast}=O(r^{-1}),\qquad s_{mIJ}^{\ast}=O(r^{-2}),\qquad r\to0.
	\label{eq:generalized_tbie_kernel_orders}
\end{equation}
Thus, the integral containing $d_{mIJ}^{\ast}$ is interpreted as a Cauchy principal value, whereas that containing $s_{mIJ}^{\ast}$ is hypersingular and requires a Hadamard finite part or an equivalent regularization. In the single-domain crack formulation, the DBIE is applied on the external boundary and the TBIE on one crack-face, avoiding duplicate displacement equations on coincident faces~\cite{saez1995hypersingular,dominguez2003hypersingular}.

For purely elastic problems, the piezoelectric coupling coefficients vanish and the electric components are omitted. The generalized vectors and kernels then reduce to their two-component mechanical counterparts. Equations~\eqref{eq:DBIE_piezo} and~\eqref{eq:TBIE_piezo_general} thus also provide the elastic displacement and traction BIEs.

\subsection{Mechanical and electric crack-face conditions}

\subsubsection{Mechanical contact}
\label{subsec:mechanical_crack_face_contact}

\begin{figure}[pos=htbp]
	\centering
	\includegraphics[scale=0.70]{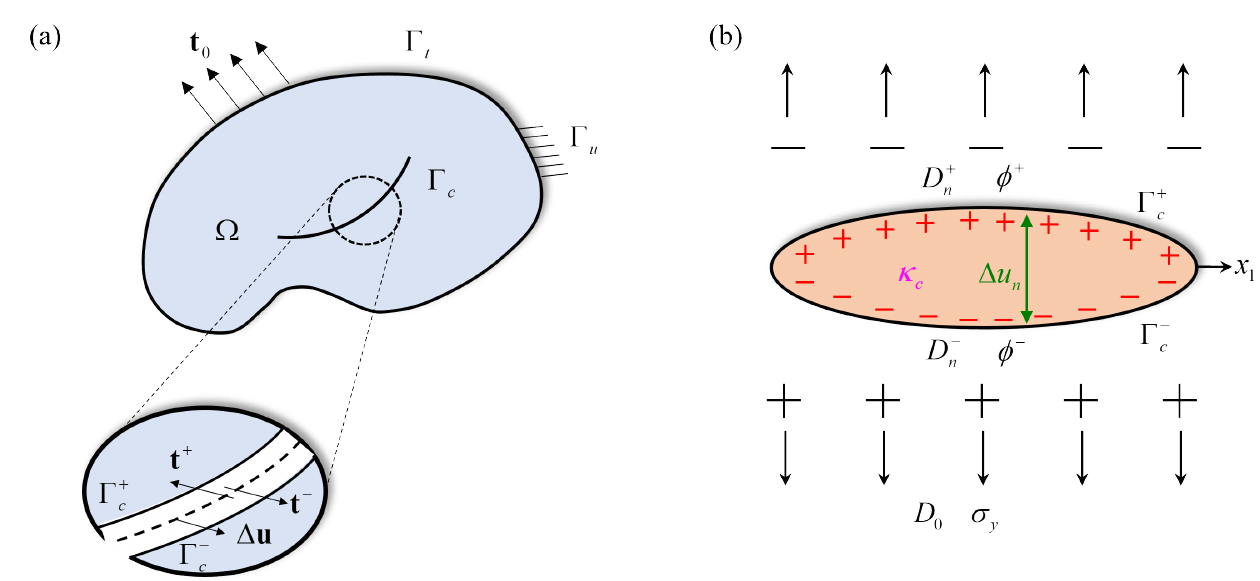}
	\caption{Schematic illustration of crack-face conditions: (a) mechanical crack-face quantities and contact kinematics, and (b) electric crack-face quantities for a semipermeable crack under electromechanical loading.}
	\label{fig:CPT4_BCs}
\end{figure}

Figure~\ref{fig:CPT4_BCs} identifies the two crack-faces and the local mechanical and electric quantities used in the contact and transmission conditions.

Let $\Gamma_c^+$ and $\Gamma_c^-$ denote the opposing crack-faces. A common unit normal $\mathbf N_c$ points from $\Gamma_c^-$ toward $\Gamma_c^+$, and $\mathbf s_c$ is a common unit tangent. The outward normals on the faces are $\mathbf N^+=-\mathbf N_c$ and $\mathbf N^-=\mathbf N_c$. Define the normal opening and tangential relative displacement by
\begin{equation}
	\Delta\mathbf u=\mathbf u^+-\mathbf u^-,
	\qquad
	\Delta u_n=\Delta\mathbf u\cdot\mathbf N_c,
	\qquad
	\Delta u_t=\Delta\mathbf u\cdot\mathbf s_c.
	\label{eq:crack_relative_displacement}
\end{equation}
With $\mathbf t^+$ denoting the outward mechanical traction on $\Gamma_c^+$, let
\begin{equation}
	t_n=\mathbf t^+\cdot\mathbf N_c,
	\qquad
	t_t=\mathbf t^+\cdot\mathbf s_c.
	\label{eq:crack_contact_tractions}
\end{equation}
Thus, $t_n>0$ denotes compressive contact pressure. For an initially closed crack, the unilateral normal contact conditions are
\begin{equation}
	t_n\geq 0,
	\qquad
	\Delta u_n\geq 0,
	\qquad
	t_n\Delta u_n=0.
	\label{eq:signorini_contact}
\end{equation}
Tangential contact is constrained by Coulomb friction, where $\mu_f$ is the friction coefficient:
\begin{equation}
	|t_t|\leq\mu_f t_n.
	\label{eq:coulomb_friction}
\end{equation}
For monotonic loading from an initially unslipped state, sticking corresponds to $\Delta u_t=0$, whereas sliding satisfies $|t_t|=\mu_f t_n$ and $t_t\Delta u_t\leq0$. The latter condition ensures that friction opposes relative slip. The contact state is determined during the solution process.

\subsubsection{Electric transmission}
\label{subsec:electrical_crack_face_conditions}

\begin{figure}[pos=htbp]
	\centering
	\includegraphics[scale=0.58]{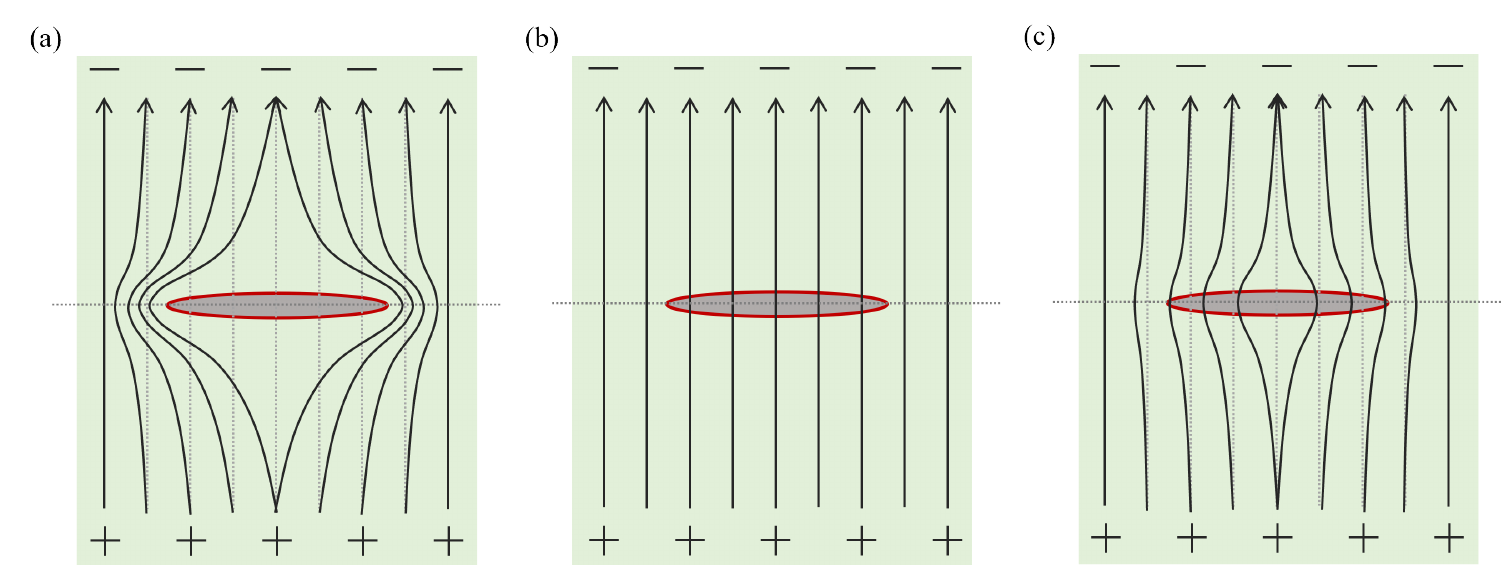}
	\caption{Schematic illustration of electric crack-face boundary conditions: (a) impermeable, (b) permeable, and (c) semipermeable conditions.}
	\label{fig:Electric_BCs}
\end{figure}

In a piezoelectric solid, the electric condition depends on whether the crack-faces are open or in contact. For open faces, the impermeable, permeable, and semipermeable conditions are illustrated in Fig.~\ref{fig:Electric_BCs}.

Let $\Delta\phi=\phi^+-\phi^-$ denote the potential jump, and let $D_n^\pm=D_i^\pm N_i^\pm$ denote the normal electric displacement with respect to each face's outward normal. The crack-medium electric displacement, projected onto $\mathbf N_c$, is $D_n^c=D_n^-=-D_n^+$. For an impermeable crack,
\begin{equation}
	D_n^+=D_n^-=0.
	\label{eq:impermeable_crack}
\end{equation}
For an ideal permeable crack, the potential is continuous, whereas electric displacement may be transmitted:
\begin{equation}
	\Delta\phi
	=
	\phi^+-\phi^-
	=
	0,
	\qquad
	D_n^++D_n^-=0.
	\label{eq:permeable_crack}
\end{equation}
For a semipermeable crack containing a dielectric medium,
\begin{equation}
	D_n^-
	=
	-D_n^+
	=
	D_n^c
	=
	-\kappa_c
	\frac{\Delta\phi}{\Delta u_n},
	\qquad
	\Delta u_n>0.
	\label{eq:semi_permeable_crack}
\end{equation}
Here $\kappa_c$ is the permittivity of the medium inside the crack. The semipermeable relation applies only to open faces, for which $\Delta u_n>0$. When the faces are closed, the electric contact condition adopted here is $\Delta\phi=0$; Eq.~\eqref{eq:semi_permeable_crack} is not evaluated at $\Delta u_n=0$.

\subsection{BBML boundary representation and collocation}
\label{subsec:collocation_strategies}

The BBML framework represents unknown boundary fields by NNs and
determines their parameters by enforcing BIEs at selected boundary
collocation points. The NN inputs are the boundary coordinates
$(x_1,x_2)$, and the outputs are the boundary quantities that remain
unknown after the prescribed boundary conditions have been applied.
For piezoelectric problems, these quantities are selected from
$u_1$, $u_2$, $\phi$, $t_1$, $t_2$, and $D_n$ according to the boundary
conditions. For purely elastic problems, the electric components
are omitted.

The overall BBML workflow for two-dimensional piezoelectric problems
is described in Ref.~\cite{zhang2026novel}.
Here, we focus on the boundary representation and collocation strategy
used in the present crack formulation.

A fully connected feed-forward NN, or a collection of such networks,
represents the unknown quantities on the regular boundary segments.
For a network with one hidden layer containing $M$ neurons, an output
component can be expressed as
\begin{equation}
	\widehat q_A(\mathbf{x};\boldsymbol\theta)
	=
	\sum_{a=1}^{M}
	W_{Aa}\,
	\rho(w_{a1}x_1+w_{a2}x_2+b_a)
	+c_A,
	\qquad \mathbf{x}\in\Gamma,
	\label{eq:bbml_boundary_nn}
\end{equation}
where $\rho$ is the activation function and
$\boldsymbol\theta$ collects the trainable weights and biases.
For deeper networks, additional hidden-layer transformations precede
the output layer. The prescribed boundary quantities enter the BIEs
directly; the NNs represent only the unknown quantities.

At a boundary collocation point $\boldsymbol\xi_k$, substituting
the predicted and prescribed boundary quantities into the
appropriate BIE yields a residual vector
$\mathbf R_k(\boldsymbol\theta)$. The BIE contribution to the
training loss is~\cite{zhang2024boundary}
\begin{equation}
	\mathcal L_{\mathrm{BIE}}(\boldsymbol\theta)
	=
	\frac{1}{N_{\mathrm{col}}}
	\sum_{k=1}^{N_{\mathrm{col}}}
	\left\|\mathbf R_k(\boldsymbol\theta)\right\|_2^2,
	\label{eq:BBML_BIE_loss}
\end{equation}
where $N_{\mathrm{col}}$ is the number of boundary collocation
points. Once the boundary quantities are determined, internal fields
can be evaluated using the boundary integral representation.

The collocation points are the source points
$\boldsymbol\xi_k$ at which the BIE residuals are enforced.
By contrast, the field point $\mathbf{x}$ varies along the boundary
during integration. Gaussian quadrature points are used to evaluate
the boundary integrals and need not coincide with the collocation
points.

\begin{figure}[pos=htbp]
	\centering
	\includegraphics[scale=0.85]{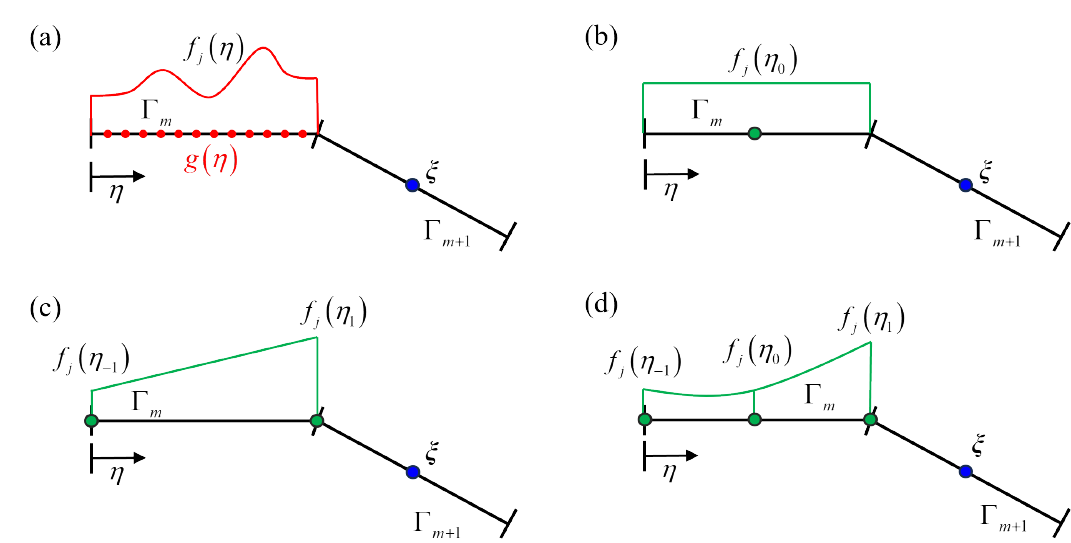}
	\caption{Boundary evaluation strategies in the BBML framework:
		(a) direct NN evaluation at Gaussian points;
		(b)--(d) node-based NN evaluation followed by constant, linear,
		and quadratic interpolation, respectively.}
	\label{fig:bbml_collocation}
\end{figure}

Figure~\ref{fig:bbml_collocation} shows two strategies for
evaluating boundary quantities at Gaussian integration points.
In Strategy~1 (S1), the NN is evaluated directly at these points.
In Strategy~2 (S2), the NN is evaluated at boundary interpolation
nodes, and the values at the Gaussian points are obtained using
constant, linear, or quadratic shape functions.
These cases are denoted S2-Const., S2-Lin., and S2-Quad.,
respectively.

For a regular boundary segment $\Gamma_m$ parameterized by
$\eta\in[-1,1]$, a representative BIE integral is approximated by
\begin{equation}
	\int_{\Gamma_m}
	\mathcal K_{IJ}(\mathbf{x},\boldsymbol\xi)
	f_J(\mathbf{x})\,\mathrm{d}\Gamma
	\approx
	\sum_{g=1}^{G}
	\mathcal K_{IJ}(\mathbf{x}_g,\boldsymbol\xi)
	f_J(\mathbf{x}_g)\,
	w_gJ(\eta_g),
	\label{eq:bbml_segment_quadrature}
\end{equation}
where $\mathcal K_{IJ}$ denotes the relevant BIE kernel,
$\mathbf{x}_g=\mathbf{x}(\eta_g)$ is a Gaussian integration point,
$w_g$ is its weight, and
$J(\eta_g)=\|\mathrm{d}\mathbf{x}/\mathrm{d}\eta\|$.
In S1, $f_J(\mathbf{x}_g)$ is evaluated directly by the NN.
In S2, it is obtained from the NN values at interpolation nodes:
\begin{equation}
	f_J(\mathbf{x}_g)
	\approx
	\sum_{a=1}^{l}
	N_a(\eta_g)f_J(\mathbf{x}_a),
	\label{eq:bbml_node_interpolation}
\end{equation}
where $N_a$ is a local shape function and $l$ is the number of
interpolation nodes on the segment.

In conventional collocation BEM, nodal boundary values are the
unknown degrees of freedom. In the present BBML formulation,
the unknown boundary fields on regular segments are instead
determined through the NN parameters, while the collocation points
sample the BIE residuals used for training.

S2-Quad. is adopted for numerical integration on regular boundary
segments in the crack examples. The DBIE residual is enforced on
the external boundary, whereas the TBIE residual is enforced on
one crack-face. Singular integrals associated with a source point
on an integration segment require the corresponding singular or
finite-part treatment rather than the regular quadrature expression
in Eq.~\eqref{eq:bbml_segment_quadrature}.
Crack-face contact and electric transmission provide additional
residuals, as described in
Section~\ref{subsec:implementation_crack_face_conditions}.
The CTNN representation and its collocation strategy are described
in Section~\ref{subsec:collocation_strategy_ctnns}.

\section{Single-domain BBML formulation for crack problems}
\label{sec:bbml_formulation}

The boundary of the cracked body consists of the external boundary
$\Gamma_e$ and the two geometrically coincident crack-faces
$\Gamma_c^+$ and $\Gamma_c^-$. In the single-domain formulation,
the crack is represented by crack-opening displacements (CODs).
For piezoelectric problems, the displacement jump is extended to
include the electric potential jump, yielding the extended
crack-opening displacements (ECODs). This representation avoids
assigning independent unknown fields to the two coincident
crack-faces.

\subsection{Crack-face TBIE in terms of ECODs}
\label{subsec:tbie_singledomain_crack}

Starting from the generalized TBIE in
Section~\ref{subsec:TBIE_piezo}, we separate the contributions
from the external boundary $\Gamma_e$ and the two crack-faces
$\Gamma_c^+$ and $\Gamma_c^-$.
For the complete cracked boundary
$\Gamma=\Gamma_e\cup\Gamma_c^+\cup\Gamma_c^-$,
the TBIE can be written as~\cite{rodriguez2019crack,xie2014direct,garcia20082,garcia2005anisotropic}
\begin{align}
	c_{IJ}(\boldsymbol{\xi})t_J(\boldsymbol{\xi})
	&=
	N_m(\boldsymbol{\xi})
	\int_{\Gamma_e}
	d_{mIJ}^{\ast}(\mathbf{x},\boldsymbol{\xi})
	t_J(\mathbf{x})
	\,\mathrm{d}\Gamma(\mathbf{x})
	-
	N_m(\boldsymbol{\xi})
	\int_{\Gamma_e}
	s_{mIJ}^{\ast}(\mathbf{x},\boldsymbol{\xi})
	u_J(\mathbf{x})
	\,\mathrm{d}\Gamma(\mathbf{x})
	\nonumber\\
	&\quad
	+
	N_m(\boldsymbol{\xi})
	\int_{\Gamma_c^+}
	d_{mIJ}^{\ast}(\mathbf{x},\boldsymbol{\xi})
	t_J^+(\mathbf{x})
	\,\mathrm{d}\Gamma(\mathbf{x})
	-
	N_m(\boldsymbol{\xi})
	\int_{\Gamma_c^+}
	s_{mIJ}^{\ast}(\mathbf{x},\boldsymbol{\xi})
	u_J^+(\mathbf{x})
	\,\mathrm{d}\Gamma(\mathbf{x})
	\nonumber\\
	&\quad
	+
	N_m(\boldsymbol{\xi})
	\int_{\Gamma_c^-}
	d_{mIJ}^{\ast}(\mathbf{x},\boldsymbol{\xi})
	t_J^-(\mathbf{x})
	\,\mathrm{d}\Gamma(\mathbf{x})
	-
	N_m(\boldsymbol{\xi})
	\int_{\Gamma_c^-}
	s_{mIJ}^{\ast}(\mathbf{x},\boldsymbol{\xi})
	u_J^-(\mathbf{x})
	\,\mathrm{d}\Gamma(\mathbf{x}).
	\label{eq:tbie_complete_cracked_boundary_split}
\end{align}

Here, $\boldsymbol{\xi}$ is the source point and $\mathbf{x}$ is the
integration point. Their outward unit normals are denoted by
$\mathbf N(\boldsymbol{\xi})$ and $\mathbf N(\mathbf{x})$,
respectively. The generalized quantities $u_J$ and $t_J$
retain the definitions given previously.
At a smooth boundary point,
$c_{IJ}(\boldsymbol{\xi})=\tfrac12\delta_{IJ}$.
For compactness, the singular integral symbols are omitted in
Eq.~\eqref{eq:tbie_complete_cracked_boundary_split};
integrals containing $d_{mIJ}^{\ast}$ and $s_{mIJ}^{\ast}$
are interpreted as Cauchy principal values and Hadamard finite
parts, respectively, where singular.

The ECOD is defined as the jump of the generalized displacement
vector across the crack-faces:
\begin{equation}
	\Delta\mathbf u
	=
	\mathbf u^+-\mathbf u^-
	=
	\begin{bmatrix}
		\Delta u_1\\
		\Delta u_2\\
		\Delta\phi
	\end{bmatrix},
	\qquad
	\Delta\phi=\phi^+-\phi^-.
	\label{eq:ECOD_definition}
\end{equation}

On the two crack-faces, generalized traction equilibrium gives
\begin{equation}
	t_J^+(\mathbf{x})+t_J^-(\mathbf{x})=0,
	\qquad \mathbf{x}\in\Gamma_c.
	\label{eq:crack_traction_equilibrium}
\end{equation}
Because the two faces coincide geometrically but have opposite
outward normals, the kernels satisfy
\begin{equation}
	d_{mIJ}^{\ast}(\mathbf{x}^+,\boldsymbol{\xi})
	=
	d_{mIJ}^{\ast}(\mathbf{x}^-,\boldsymbol{\xi}),
	\qquad
	s_{mIJ}^{\ast}(\mathbf{x}^+,\boldsymbol{\xi})
	=
	-s_{mIJ}^{\ast}(\mathbf{x}^-,\boldsymbol{\xi}).
	\label{eq:tbie_kernel_symmetry_crack}
\end{equation}
Using Eqs.~\eqref{eq:ECOD_definition}--\eqref{eq:tbie_kernel_symmetry_crack},
the crack-face integrals containing $d_{mIJ}^{\ast}t_J^\pm$
cancel, while those containing $s_{mIJ}^{\ast}u_J^\pm$
combine into an integral of $\Delta u_J$ over one crack-face.

For a source point on $\Gamma_c^+$, the limiting form of the
TBIE accounts for the coincidence of the two faces.
Its free-term contribution is
\begin{equation}
	\frac12
	\left[
	t_I^+(\boldsymbol{\xi})-t_I^-(\boldsymbol{\xi})
	\right]
	=
	t_I^+(\boldsymbol{\xi}),
	\qquad \boldsymbol{\xi}\in\Gamma_c^+,
	\label{eq:tbie_crack_free_term}
\end{equation}
where the equality follows from
Eq.~\eqref{eq:crack_traction_equilibrium}.
Consequently, the crack-face TBIE becomes
\begin{align}
	t_I^+(\boldsymbol{\xi})
	&=
	N_m^+(\boldsymbol{\xi})
	\int_{\Gamma_e}
	d_{mIJ}^{\ast}(\mathbf{x},\boldsymbol{\xi})
	t_J(\mathbf{x})
	\,\mathrm{d}\Gamma(\mathbf{x})
	\nonumber\\
	&\quad-
	N_m^+(\boldsymbol{\xi})
	\int_{\Gamma_e}
	s_{mIJ}^{\ast}(\mathbf{x},\boldsymbol{\xi})
	u_J(\mathbf{x})
	\,\mathrm{d}\Gamma(\mathbf{x})
	\nonumber\\
	&\quad-
	N_m^+(\boldsymbol{\xi})
	\operatorname{f.p.}
	\int_{\Gamma_c^+}
	s_{mIJ}^{\ast}(\mathbf{x},\boldsymbol{\xi})
	\Delta u_J(\mathbf{x})
	\,\mathrm{d}\Gamma(\mathbf{x}),
	\qquad \boldsymbol{\xi}\in\Gamma_c^+.
	\label{eq:tbie_crack_piezo}
\end{align}
Thus, the crack is represented through the ECOD on
$\Gamma_c^+$ without assigning independent displacement
unknowns to both coincident crack-faces.

For an infinite-domain crack, the external boundary contributions
vanish. Equation~\eqref{eq:tbie_crack_piezo} then reduces to
\begin{equation}
	t_I^+(\boldsymbol{\xi})
	+
	N_m^+(\boldsymbol{\xi})
	\int_{\Gamma_c^+}
	s_{mIJ}^{\ast}(\mathbf{x},\boldsymbol{\xi})
	\Delta u_J(\mathbf{x})
	\,\mathrm{d}\Gamma(\mathbf{x})
	=
	0,
	\qquad
	\boldsymbol{\xi}\in\Gamma_c^+.
	\label{eq:tbie_infinite_piezo}
\end{equation}

Equation~\eqref{eq:tbie_infinite_piezo} shows that the crack problem
can be formulated directly in terms of the crack-face traction
and the ECOD. The two coincident crack-faces do not need to be
represented by separate conventional boundary unknowns.

\begin{figure}[pos=htbp]
	\centering
	\includegraphics[scale=0.9]{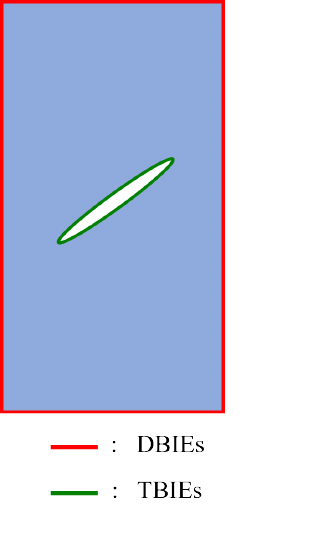}
	\caption{Hybrid DBIE--TBIE formulation for a finite plate with
		an inclined crack. DBIEs are enforced on the external boundary
		(red), while the crack is represented by ECODs in the TBIEs
		enforced on one crack-face (green).}
	\label{fig:hybrid_dbie_tbie}
\end{figure}

When an external boundary is present, the crack-face TBIE in
Eq.~\eqref{eq:tbie_crack_piezo} is combined with DBIEs enforced
on $\Gamma_e$. This hybrid DBIE--TBIE formulation is illustrated
in Fig.~\ref{fig:hybrid_dbie_tbie} and is used for the finite-domain
crack examples~\cite{zhang2002hypersingular}.

\subsection{Implementation of crack-face boundary conditions}
\label{subsec:implementation_crack_face_conditions}

In classical numerical methods such as FEM, BEM and XFEM, semipermeable crack-face conditions are often enforced through iterative procedures.
For example, the iterative capacitor analogy (ICA)~\cite{kuna2010fracture,wippler2004towards} relates the electric potential jump to the CODs and the normal electric displacement inside the crack, but requires repeated updates of the crack-face variables.
Although effective, such approaches increase the computational cost and complicate the implementation.
Similarly, XFEM-based formulations often rely on enrichment functions and load-controlled iterations to capture the coupled electromechanical response.

In the present BBML framework, the mechanical and electric crack-face conditions are incorporated directly into the loss function.
Thus, the crack-face state is determined during the optimization process, without introducing a separate state-update loop.
The BIE residuals enforce the boundary integral equations, while additional crack-face residuals enforce the unilateral contact, friction, and electric crack-face conditions.

For the mechanical contact constraints, the Signorini condition
and the Coulomb friction law introduced in
Section~\ref{subsec:mechanical_crack_face_contact}
are used to construct the contact residuals.
Under the monotonic loading assumptions stated there,
the normal and tangential complementarity pairs are
$(\Delta u_n,t_n)$ and
$(|\Delta u_t|,\mu_f t_n-|t_t|)$, respectively.
The direction of sliding is enforced separately through
the friction-direction residual.

To incorporate the two complementarity pairs into the loss function,
each pair is mapped to a scalar residual using the
Fischer--Burmeister function~\cite{Fischer01011992}.
Its unregularized form,
$\Phi_0(a,b)=a+b-\sqrt{a^2+b^2}$,
satisfies
\begin{equation}
	\Phi_0(a,b)=0
	\quad\Longleftrightarrow\quad
	a\geq 0,\quad b\geq 0,\quad ab=0.
\end{equation}
To obtain a differentiable complementarity function for NN training,
a regularized form is adopted~\cite{kanzow1999jacobian},
\begin{equation}
	\Phi(a,b)
	=
	a+b-\sqrt{a^2+b^2+\delta_{\mathrm{FB}}},
	\label{eq:fb_function}
\end{equation}
where $\delta_{\mathrm{FB}}>0$ is a small smoothing parameter.
For a positive smoothing parameter, this function provides
an approximation to the complementarity conditions, with
the unregularized form recovered as
$\delta_{\mathrm{FB}}\rightarrow 0$.

The mechanical contact loss is defined over the entire
crack boundary as
\begin{equation}
	\mathcal{L}_{\mathrm{contact}}
	=
	\left\|
	\Phi(\Delta u_n,t_n)
	\right\|_{\Gamma_c}
	+
	\left\|
	\Phi(\mu_f t_n-|t_t|,\ |\Delta u_t|)
	\right\|_{\Gamma_c}.
	\label{eq:loss_contact}
\end{equation}

For the electric crack-face conditions, the residual depends
on the mechanical state of the crack.
For open crack-faces, the semipermeable relation is enforced,
whereas for closed crack-faces, electric potential continuity
is imposed.
To avoid a discontinuous switch between these two cases,
a smooth opening indicator is introduced as
\begin{equation}
	\Delta u_n^+
	=
	\frac{
		\Delta u_n+\sqrt{(\Delta u_n)^2+\delta_u}
	}{2},
	\qquad
	w_{\mathrm{open}}
	=
	\frac{\Delta u_n^+}{\Delta u_n^+ + u_0},
	\qquad
	w_{\mathrm{contact}}
	=
	1-w_{\mathrm{open}},
	\label{eq:open_contact_weights}
\end{equation}
where $\delta_u>0$ is a smoothing parameter and $u_0>0$
controls the transition between the open and contact states.
When $\Delta u_n^+$ is small compared with $u_0$,
$w_{\mathrm{open}}$ approaches zero, whereas for an opening
large compared with $u_0$, it approaches one.
The parameter $u_0$ also regularizes the denominator
in the electric loss defined below.

Alternatively, the normal opening and contact pressure
can be used jointly to construct the open and contact
indicators.
The gap- and pressure-based indicators are defined as
\begin{equation}
	\begin{aligned}
		p_{\mathrm{pos}}
		&=
		\frac{t_n+\sqrt{t_n^2+\delta_p}}{2},
		\\
		w_g
		&=
		\frac{\Delta u_n^+}{\Delta u_n^++\tau_g},
		\qquad
		w_p
		=
		\frac{p_{\mathrm{pos}}}{p_{\mathrm{pos}}+\tau_p},
	\end{aligned}
	\label{eq:alternative_gap_pressure_indicators}
\end{equation}
where $\delta_p>0$ is a smoothing parameter, and
$\tau_g>0$ and $\tau_p>0$ are transition parameters.
In this alternative formulation, the weights are defined as
\begin{equation}
	w_{\mathrm{open}}
	=
	(1-w_p)w_g,
	\qquad
	w_{\mathrm{contact}}
	=
	w_p(1-w_g).
	\label{eq:alternative_open_contact_weights}
\end{equation}
For an opening large compared with $\tau_g$ and a contact
pressure small compared with $\tau_p$,
$w_{\mathrm{open}}$ approaches one.
Conversely, for an opening small compared with $\tau_g$
and a contact pressure large compared with $\tau_p$,
$w_{\mathrm{contact}}$ approaches one.

To ensure that the frictional traction opposes the sliding
direction in the contact region, the directional loss is
defined as
\begin{equation}
	\mathcal{L}_{\mathrm{dir}}
	=
	\left\|
	w_{\mathrm{contact}}
	\left\langle t_t\,\Delta u_t \right\rangle_+
	\right\|_{\Gamma_c},
	\qquad
	\left\langle x \right\rangle_+
	=
	\frac{x+\sqrt{x^2+\delta_{\mathrm{dir}}}}{2},
	\label{eq:loss_directional}
\end{equation}
where $\delta_{\mathrm{dir}}>0$ is a smoothing parameter.
The local weight $w_{\mathrm{contact}}$ emphasizes the
directional penalty in the contact region.

The electric crack-face loss is defined as
\begin{equation}
	\mathcal{L}_{\mathrm{electric}}
	=
	\left\|
	w_{\mathrm{open}}
	\left(
	D_n^{c}
	+
	\kappa_c
	\frac{\Delta\phi}{\Delta u_n^+ + u_0}
	\right)
	+
	w_{\mathrm{contact}}\Delta\phi
	\right\|_{\Gamma_c}.
	\label{eq:electric_residual_smooth}
\end{equation}
Here, the first term corresponds to the semipermeable
crack-face condition for open crack-faces, while the second
term imposes potential continuity in the contact state.

Finally, the total crack-face constraint loss is written as
\begin{equation}
	\mathcal{L}_{\Gamma_c}
	=
	w_{\mathrm{c}}\mathcal{L}_{\mathrm{contact}}
	+
	w_{\mathrm{e}}\mathcal{L}_{\mathrm{electric}}
	+
	w_{\mathrm{d}}\mathcal{L}_{\mathrm{dir}},
	\label{eq:total_crack_face_loss}
\end{equation}
where $w_{\mathrm{c}}$, $w_{\mathrm{e}}$ and
$w_{\mathrm{d}}$ balance the contributions of the contact,
electric, and directional friction losses, respectively.
These loss weights are distinct from the local indicators
$w_{\mathrm{open}}$ and $w_{\mathrm{contact}}$.

The overall training objective combines the residuals of the BIEs
with several crack-face constraint losses and can therefore be
regarded as a multi-task optimization problem.
The loss weights control the relative contributions of these terms
to the training objective.
Unless otherwise stated, all loss weights are set to unity in the
numerical examples. The influence of loss weighting is examined
separately in the curved-crack example presented in
Section~\ref{subsec:curved_piezo_crack_tension}.
For that analysis, the selected weights remain fixed within each
training run.

\section{COD-based crack-tip neural networks}
\label{sec:ctnn}

In the single-domain formulation, the crack is represented by the
ECOD, $\Delta u_I=u_I^+-u_I^-$, rather than by independent
displacement fields on the two coincident crack-faces.
Its leading near-tip term varies as $r^{1/2}$, where $r$ is
the distance from the crack tip.
The CTNN incorporates this behavior into the local boundary
representation.

\begin{figure}[pos=htbp]
	\centering
	\includegraphics[scale=0.9]{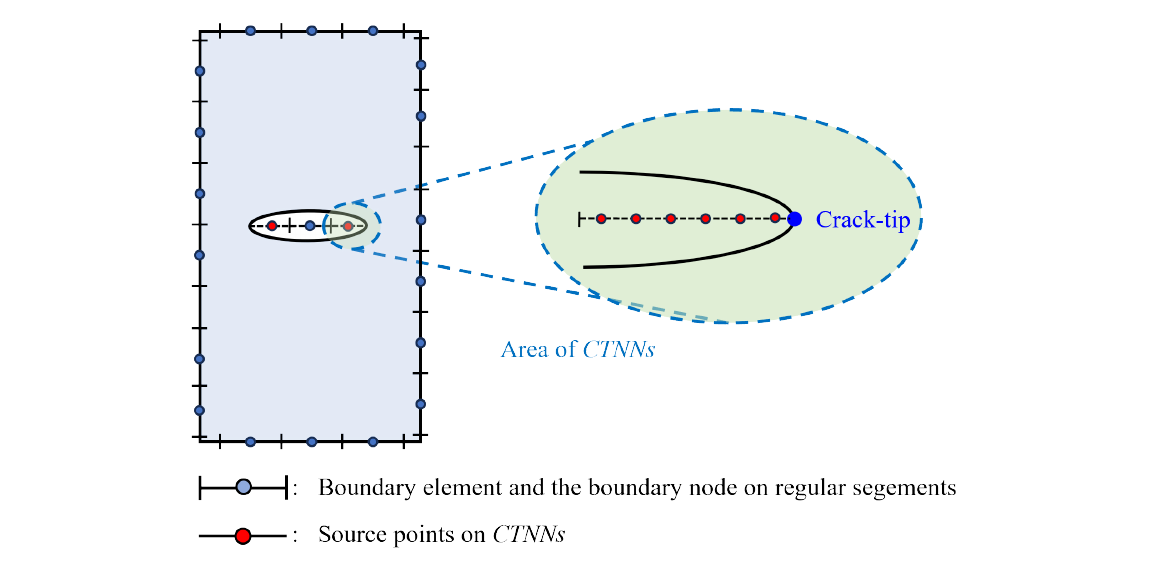}
	\caption{Boundary partition used with COD-based CTNNs. Blue circles
		mark boundary nodes on regular segments, while red points in the
		enlarged view mark TBIE source points on the CTNN segment next to a
		crack tip.}
	\label{fig:ctnn_regular_segments}
\end{figure}

Figure~\ref{fig:ctnn_regular_segments} illustrates the boundary
partition. The blue circles mark boundary nodes on regular segments,
whereas the red points in the enlarged near-tip view are source
points used to enforce the TBIE on a CTNN segment.
A local CTNN segment extends from each crack tip along the crack
line. Any crack portions outside the CTNN regions, together with
the external boundary, are represented by regular segments.
When the two CTNN regions cover the entire crack, no regular
crack-face segments are needed.

The earlier BBML--CTNN formulation used separate asymptotic
representations of near-tip displacement and traction
~\cite{zhang2026novel}. In the present single-domain formulation,
the opposing crack-faces are combined through the ECOD, so the
CTNN approximates the near-tip displacement jump rather than an
independent crack-face traction field. The CTNN coefficients and
the NN parameters on regular segments are trained together using
the DBIE residuals on the external boundary and the TBIE residuals
on the crack line.

\Needspace{12\baselineskip}
\subsection{Near-tip ECOD representation}

For each generalized component $I$, the near-tip ECOD is represented
by a truncated asymptotic expansion with trainable coefficients
$a_{Il}$:
\begin{equation}
	\Delta u_I(r)
	=
	\sum_{l=0}^{N_t-1}
	a_{Il}r^{1/2+l},
	\qquad r\geq0.
	\label{eq:ctnn_ecod_tbie}
\end{equation}
Here, $N_t$ is the number of retained terms.
The first two components represent the mechanical CODs, while
the third represents the electric potential jump in a
piezoelectric solid.
For a purely elastic solid, only the mechanical components
are retained.
A separate local distance $r$ and set of coefficients are used
for each crack-tip.

The coefficients $a_{Il}$ are determined together with the
parameters of the NNs representing the remaining boundary fields
by minimizing the BIE and crack-face residuals.
In particular, the leading coefficients $a_{I0}$ determine the
near-tip opening amplitudes from which the SIFs and EDIF are
extracted using the corresponding local crack-tip relations.

\subsection{Crack-tip integration in the TBIE}

The single-domain formulation combines the contributions from
the two coincident crack-faces before evaluating the TBIE.
The generalized tractions on the opposing faces satisfy
$t_I^++t_I^-=0$: this relation includes mechanical traction
equilibrium and, for the electric component, continuity of the
normal electric displacement expressed using the opposing
outward normals.
Because the displacement-derived kernel
$d_{mIJ}^{\ast}$ has the same value at corresponding points
on the two faces, their generalized-traction contributions
cancel:
\begin{equation}
	\int_{\Gamma_c^+}
	d_{mIJ}^{\ast}t_J^+\,\mathrm{d}\Gamma
	+
	\int_{\Gamma_c^-}
	d_{mIJ}^{\ast}t_J^-\,\mathrm{d}\Gamma
	=
	0.
	\label{eq:ctnn_crack_traction_cancellation}
\end{equation}
In contrast, the kernel $s_{mIJ}^{\ast}$ changes sign when the
outward normal on the integration face is reversed.
Consequently, the displacement contributions from the two
faces combine into an integral containing the ECOD:
\begin{equation}
	\int_{\Gamma_c^+}
	s_{mIJ}^{\ast,+}u_J^+\,\mathrm{d}\Gamma
	+
	\int_{\Gamma_c^-}
	s_{mIJ}^{\ast,-}u_J^-\,\mathrm{d}\Gamma
	=
	\int_{\Gamma_c}
	s_{mIJ}^{\ast,+}\Delta u_J\,\mathrm{d}\Gamma.
	\label{eq:ctnn_crack_ecod_integral}
\end{equation}
Thus, the crack-face contribution is expressed through
Eq.~\eqref{eq:ctnn_ecod_tbie}; no separate approximation or
integration of a crack-face traction term proportional to
$r^{-1/2}$ is required.
This cancellation does not imply that the contact traction
vanishes: it may be nonzero and is still determined by the
TBIE and the crack-face conditions.

\subsection{Collocation strategy for CTNNs}
\label{subsec:collocation_strategy_ctnns}

The CTNN is a local near-tip representation, distinct from
the general NNs used on regular boundary segments.
Its unknowns are the coefficients of the prescribed
asymptotic terms.
If $N_t$ terms are retained for each generalized component,
each crack-face collocation point supplies one TBIE residual
equation per component.
A necessary counting condition is therefore
\begin{equation}
	N_{\mathrm{col}}^{\mathrm{CTNN}}
	\geq
	N_t.
	\label{eq:ctnn_collocation_number}
\end{equation}
For example, at least five collocation points are used when
five asymptotic terms are retained.
This count alone does not guarantee that the coefficients
are accurately identified; the locations of the collocation
points and the conditioning of the resulting equations also
matter.

At the Gaussian integration points on a CTNN segment, the
ECOD is evaluated directly from
Eq.~\eqref{eq:ctnn_ecod_tbie}, without polynomial
shape-function interpolation.
When the source point lies on that segment, direct evaluation
of the ECOD at Gaussian points is combined with the
finite-part treatment of the hypersingular TBIE integral
described above.
\subsection{Extraction of fracture parameters}
\label{subsec:fracture_parameter_extraction}

The fracture parameters are extracted directly from the leading coefficient of the CTNNs-based ECODs expansion in Eq.~\eqref{eq:ctnn_ecod_tbie}. 
In this expansion, the coefficient vector $\mathbf{a}_0$ controls the square-root behavior of ECODs and therefore contains the fracture parameters.

For piezoelectric materials, the theoretical near-tip ECODs can be written as~\cite{garcia20082, rodriguez2019crack, garcia2005anisotropic}.
\begin{equation}
	\Delta \mathbf{u}(r)
	=
	\sqrt{\frac{8r}{\pi}}
	\,
	\operatorname{Re}
	\left\{
	\mathbf{B}
	\begin{bmatrix}
		K_{\mathrm{II}} \\
		K_{\mathrm{I}} \\
		K_{\mathrm{IV}}
	\end{bmatrix}
	\right\},
	\label{eq:ECOD_asymptotic_extraction}
\end{equation}
where $\mathbf{B}$ is the complex Stroh material matrix defined in Section~\ref{subsec:BIE_piezo}, and $K_{\mathrm{I}}$, $K_{\mathrm{II}}$, and $K_{\mathrm{IV}}$ denote the Mode-I, Mode-II and electric displacement intensity factors, respectively.

Comparing the coefficients of $r^{1/2}$ in Eqs.~\eqref{eq:ctnn_ecod_tbie} and~\eqref{eq:ECOD_asymptotic_extraction} gives
\begin{equation}
	\mathbf{a}_0
	=
	\sqrt{\frac{8}{\pi}}
	\,
	\operatorname{Re}
	\left\{
	\mathbf{B}
	\begin{bmatrix}
		K_{\mathrm{II}} \\
		K_{\mathrm{I}} \\
		K_{\mathrm{IV}}
	\end{bmatrix}
	\right\}.
	\label{eq:a0_fracture_relation}
\end{equation}
Since the fracture parameters are real-valued, Eq.~\eqref{eq:a0_fracture_relation} can be written as
\begin{equation}
	\mathbf{a}_0
	=
	\sqrt{\frac{8}{\pi}}
	\,
	\operatorname{Re}\{\mathbf{B}\}
	\begin{bmatrix}
		K_{\mathrm{II}} \\
		K_{\mathrm{I}} \\
		K_{\mathrm{IV}}
	\end{bmatrix}.
	\label{eq:a0_fracture_relation_matrix}
\end{equation}
Therefore, the fracture parameters are obtained directly from the leading CTNNs coefficients by
\begin{equation}
	\begin{bmatrix}
		K_{\mathrm{II}} \\
		K_{\mathrm{I}} \\
		K_{\mathrm{IV}}
	\end{bmatrix}
	=
	\sqrt{\frac{\pi}{8}}
	\,
	\left(\operatorname{Re}\{\mathbf{B}\}\right)^{-1}
	\mathbf{a}_0 .
	\label{eq:ESIF_extraction}
\end{equation}

This coefficients-based extraction avoids evaluating the ECODs at a prescribed near-tip distance. 
As a result, the fracture parameters are obtained directly from the learned leading asymptotic coefficients, which is consistent with the crack-tip behavior embedded in the CTNNs representation.

\section{Numerical examples for linear elastic problems}
\label{sec:results_elastic}

\added{The elastic examples begin with a crack-free circular-hole problem. It isolates the DBIE and compares the boundary evaluation strategies used in its numerical integration. The following crack examples then assess the single-domain TBIE formulation, the crack-face conditions, and fracture-parameter extraction with CTNNs.}

Both isotropic and anisotropic elastic materials are considered. 
The isotropic examples provide a basic verification against well-established reference solutions, while the anisotropic examples are used to examine the capability of the proposed BBML method for more general material behavior. Through these benchmark examples, the performance of the extended BBML framework is evaluated in terms of the predicted boundary fields, CODs , and extracted fracture parameters.

\added{After the pressurized-hole benchmark, the crack examples consider infinite and finite domains subjected to external loads.} Unless otherwise specified, the applied loads are normalized to unit magnitude. For instance, the remote tensile stress $\sigma_y$ represents a unit far-field stress, namely $\sigma_y=1$. Accordingly, the resulting displacement fields, CODs, and stress intensity factors (SIFs) are reported in normalized form. Due to the linearity of the considered elastic problems, results for other loading amplitudes can be obtained by direct scaling with respect to the prescribed load.

In addition to overall accuracy, particular attention is given to the sensitivity of the numerical results with respect to the size of the crack-tip representation and the number of Gaussian quadrature points used in the boundary integral. 
These studies provide a consistent basis for selecting model parameters in the subsequent analyses.

In the following numerical examples, the BBML framework
is implemented in \textsc{Matlab}~R2023a.
The NN parameters are optimized using the limited-memory
BFGS algorithm (L-BFGS)~\cite{liu1989limited}.
Depending on the computational requirements, simulations
are performed either on a local workstation running
64-bit Windows, with a 2.90~GHz Intel Core i7 processor
and 32~GB of RAM, or on the high-performance computing
(HPC) cluster at the University of Siegen.

The numerical results are evaluated using different forms of comparison depending on the purpose of each benchmark example. 
For some cases, the accuracy of the extracted fracture parameters is quantified by the relative error
\begin{equation}
	\frac{\left| K_{\mathrm{num}} - K_{\mathrm{ref}} \right|}
	{\left| K_{\mathrm{ref}} \right|},
	\label{eq:relative_error_sif}
\end{equation}
where $K_{\mathrm{num}}$ and $K_{\mathrm{ref}}$ denote the numerical and reference values of the SIFs, respectively. 
In other cases, the results are presented by direct comparison with the reference solutions in order to better illustrate the variation trends of the fracture parameters or boundary fields.

\subsection{Crack-free validation: circular hole under internal pressure}
\label{subsec:elastic_circular_hole}

\begin{figure}[pos=htbp]
	\centering
	\includegraphics[scale=0.9]{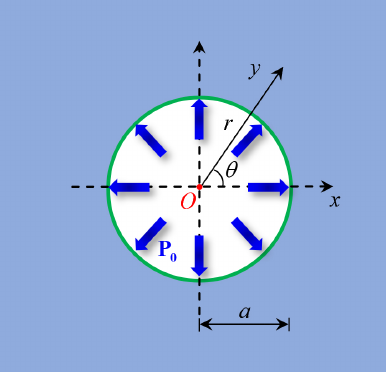}
	\caption{Infinite elastic plate with a circular hole under uniform internal pressure. The geometry is reproduced from Ref.~\cite{zhang2024boundary}.}
	\label{fig:elastic_hole_geometry}
\end{figure}

We first consider an infinite elastic plate with a circular hole subjected to uniform internal pressure $P_0=1~\mathrm{MPa}$, as shown in Fig.~\ref{fig:elastic_hole_geometry}. The material has $E=1.0\times10^6~\mathrm{N/m^2}$ and $\nu=0.3$, and plane strain is assumed. The analytical solution is given in Ref.~\cite{polyzos1998static}. 

Only the hole boundary is discretized, using 30 boundary elements. The unknown displacements are represented by a neural network with one hidden layer of 30 neurons and a $\tanh$ activation function. The prescribed tractions enter the BIE directly.

Four strategies are compared for evaluating the boundary quantities at the Gaussian integration points. In S1, the NN is evaluated directly at these points. In S2, the NN is evaluated at boundary interpolation nodes, and the values at the Gaussian points are obtained using constant, linear, or quadratic shape-function interpolation. These three cases are denoted S2-Const., S2-Lin., and S2-Quad., respectively. The four strategies therefore differ in how the boundary quantities are evaluated for numerical integration; the BIE residuals are enforced at the boundary collocation points in each case.

\begin{figure}[pos=htbp]
	\centering
	\includegraphics[scale=0.9]{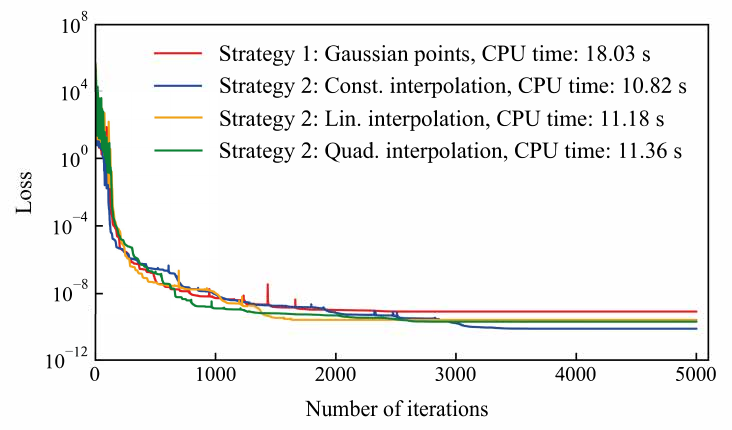}
	\caption{Loss convergence for S1 and the three S2 interpolation orders in the pressurized-hole benchmark.}
	\label{fig:elastic_hole_loss}
\end{figure}

The loss curves in Fig.~\ref{fig:elastic_hole_loss} stabilize after approximately 2000 iterations. The measured training times range from about 10 to 18~s. Among the tested strategies, S1 takes the longest because the NN is evaluated at all Gaussian integration points.

\begin{figure}[pos=htbp]
	\centering
	\includegraphics[scale=0.9]{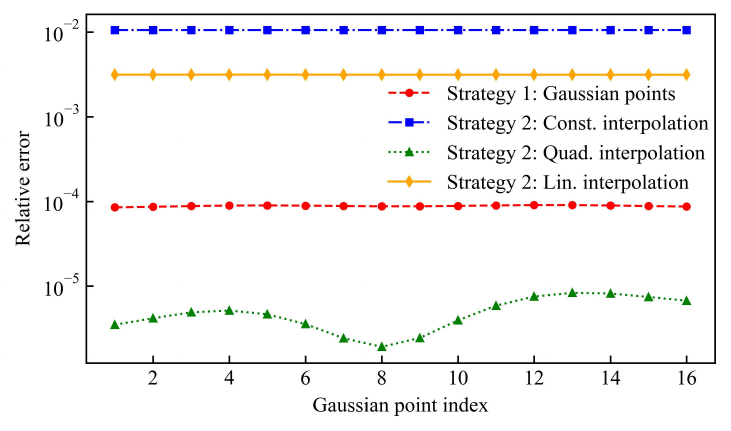}
	\caption{Relative error in the boundary displacement component $u_1$ for the four evaluation strategies in the pressurized-hole benchmark.}
	\label{fig:elastic_hole_error}
\end{figure}

Figure~\ref{fig:elastic_hole_error} compares the relative error in $u_1$ at 16 Gaussian points on a selected portion of the boundary. S2-Quad. gives errors of order $10^{-5}$, compared with about $10^{-4}$ for S1 and $10^{-3}$--$10^{-2}$ for S2-Const. and S2-Lin. Thus, the lower-order node-based interpolations reduce the number of NN evaluations but introduce appreciable interpolation error in this problem.

The displacement errors in Fig.~\ref{fig:elastic_hole_error}, together with the training times shown in Fig.~\ref{fig:elastic_hole_loss}, support the use of S2-Quad. for regular boundary segments in the following crack examples. The crack-face TBIE is assessed separately in those examples.

\subsection{Straight crack in an infinite domain under remote tension}
\label{sec:Straight crack in an infinite domain under remote tension}
\begin{figure}[pos=htbp]
	\centering
	\includegraphics[scale=0.75]{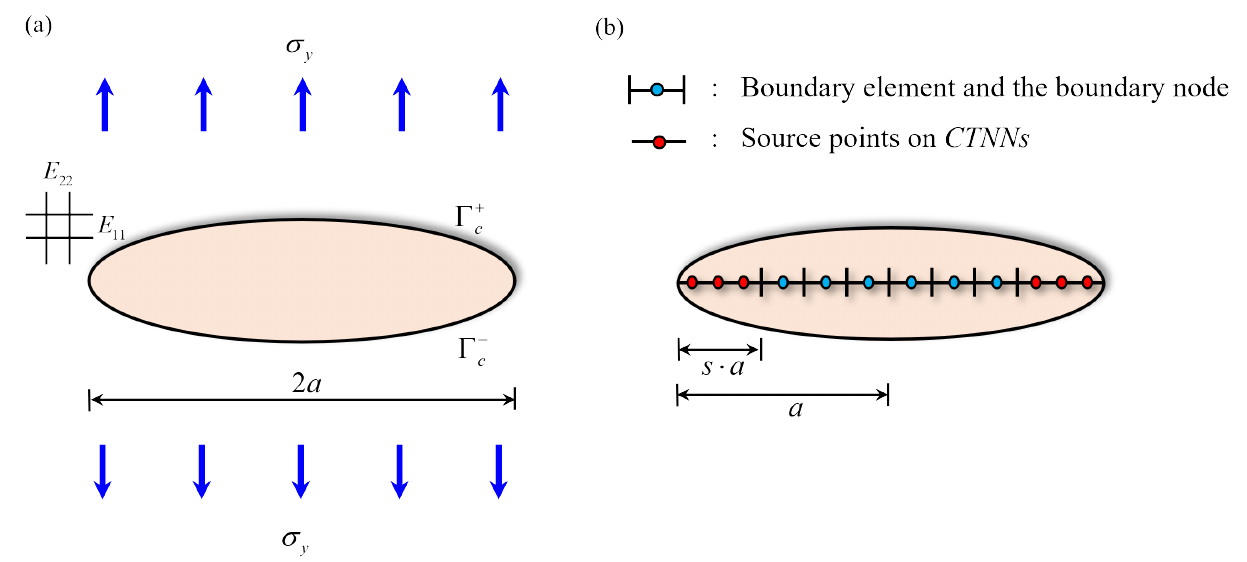}
	\caption{(a) Straight crack in an infinite domain under far-field uniform stress $\sigma_y$. (b) Schematic illustration of different sizes of the CTNNs region.}
	\label{fig:CPT4_crack_infinite_elastic_size}
\end{figure}

\added{The first crack benchmark considers a straight crack of length $2a$}
embedded in an infinite isotropic elastic domain under remote
tensile loading, as shown in
Fig.~\ref{fig:CPT4_crack_infinite_elastic_size}(a).
This configuration admits a closed-form solution for the stress
intensity factor and therefore provides a suitable reference
problem for validating the proposed framework.
For all straight-crack examples in an infinite domain considered
in \added{this study}, the crack half-length is normalized by taking
$a=1$, where $a$ denotes the characteristic length scale used
in the numerical formulation.

Since the domain is infinite, only the crack-faces needs to
be discretized.
The near-tip fields are represented by CTNNs, while the portion
of the crack boundary away from the crack-tips is divided into
eight boundary segments, with three collocation points placed
on each segment to enforce the BIEs.
The NNs used to represent the boundary quantities away from
the crack-tips has 1 hidden layer containing 10 neurons,
with the hyperbolic tangent function \textit{Tanh} used as activation function.

This example is used for three purposes.
First, the influence of the CTNNs size on the computed SIFs is examined.
This is important because the accuracy of fracture analysis
is usually sensitive to the near-tip discretization.
Second, the influence of Gaussian quadrature is investigated,
since the present formulation is based on BIEs involving
singular kernels.
Third, the extraction of fracture parameters using
Eq.~\eqref{eq:ESIF_extraction} is verified.

\subsubsection{Sensitivity analysis of the CTNNs size}

The influence of the CTNNs size on the accuracy of the computed fracture parameters is investigated.
The CTNNs size is characterized by the ratio \(s/a\), where \(s\) denotes the length of the CTNNs region measured from a crack tip and \(a\) is the crack half-length.
The ratio \(s/a\) is varied from \(0.1\) to \(1.0\), as illustrated schematically in Fig.~\ref{fig:CPT4_crack_infinite_elastic_size}(b).
For \(s/a<1.0\), the portions of the crack outside the CTNNs regions are discretized using six conventional discontinuous quadratic boundary elements.
When \(s/a=1.0\), each half of the crack is represented entirely by one CTNN, and no conventional boundary elements are required on the crack-faces.

The objective of this study is to assess the capability of the CTNNs to reproduce the CODs over an extended crack-tip region while maintaining accurate predictions of the SIFs.
To this end, the number of asymptotic terms in the CTNNs representation is increased progressively from two to seven.

\begin{figure}[pos=htbp]
	\centering
	\includegraphics[scale=0.9]{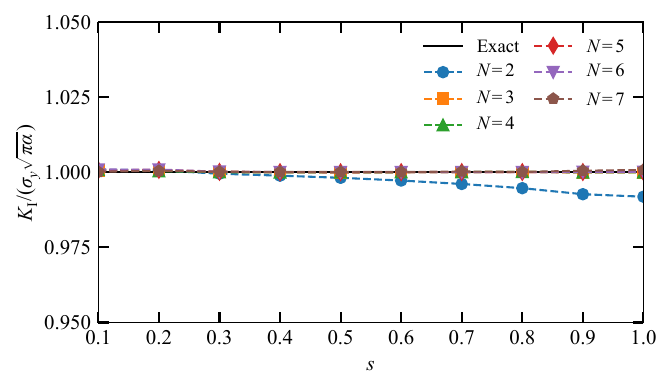}
	\caption{Normalized $K_{\mathrm{I}}$ for a straight crack in an infinite domain under tensile loading with different ratios of the CTNNs size $s$.}
	\label{fig:CPT4_KI_s}
\end{figure}

For this benchmark example, the exact normalized value of \(K_{\mathrm{I}}\) is \(1.0\).
The results presented in Fig.~\ref{fig:CPT4_KI_s} show that CTNNs containing only two asymptotic terms exhibit slightly reduced accuracy, particularly when \(s/a\) exceeds approximately \(0.4\).
As additional higher-order terms are incorporated, the accuracy improves and becomes less sensitive to the size of the CTNNs region.
With more than three asymptotic terms, accurate predictions are obtained even when \(s/a=1.0\).
In this case, the relative error of the computed \(K_{\mathrm{I}}\) remains close to \(10^{-4}\).

In the present single-domain formulation, the CTNNs represent the CODs, while the TBIE relates them to the boundary traction without requiring an independent near-tip crack-face traction representation.
The higher-order terms enable the CTNNs to represent the CODs over a larger portion of the crack while maintaining accurate SIF predictions.
For \(s/a=1.0\), the entire crack can therefore be represented by the two CTNNs without additional conventional crack-face elements, reducing the crack-face discretization effort.

\subsubsection{Sensitivity analysis of Gaussian quadrature}
\label{subsubsec:gaussian_quadrature_sensitivity}

Here, the influence of the number of Gaussian quadrature points used for evaluating the boundary integrals is investigated. 
Since the present TBIEs formulation involves hypersingular kernels and near-tip singular fields represented by CTNNs, the accuracy of the numerical integration plays an important role in the overall solution accuracy.
\begin{figure}[pos=htbp]
	\centering
	\includegraphics[scale=0.9]{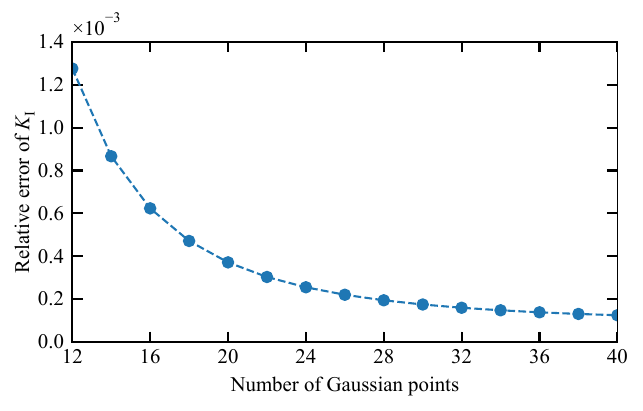}
	\caption{Sensitivity of the normalized SIF to the number of Gaussian quadrature points.}
	\label{fig:CPT4_KI_Gau}
\end{figure}

The number of Gaussian quadrature points is varied from $12$ to $40$. 
In this study, the number of asymptotic terms considered in the CTNNs is fixed at three, and the CTNNs region covers the entire half crack-face, namely $s=1.0$, according to the conclusion obtained above.

The results shown in Fig.~\ref{fig:CPT4_KI_Gau} indicate that the numerical accuracy improves significantly as the number of Gaussian quadrature points increases. 
When a relatively small number of quadrature points is used, noticeable integration errors are observed due to the strong variation of the near-tip fields and the singular nature of the TBIEs kernels. 
As the number of quadrature points increases, the numerical results converge rapidly toward the analytical solution.

Convergence is essentially achieved when approximately $36$ Gaussian quadrature points are employed. 
Beyond this value, further increasing the number of quadrature points produces only negligible improvement in the computed SIF. 
For the converged cases, the relative error of the computed $K_{\mathrm{I}}$ remains below $10^{-4}$.

The results indicate that accurate integration over the CTNNs region requires a sufficient number of Gaussian quadrature points. Accordingly, 36 Gaussian quadrature points are used in the subsequent numerical examples unless otherwise specified.

\subsection{Inclined straight crack in an infinite domain under remote tension}
\begin{figure}[pos=htbp]
	\centering
	\includegraphics[scale=0.70]{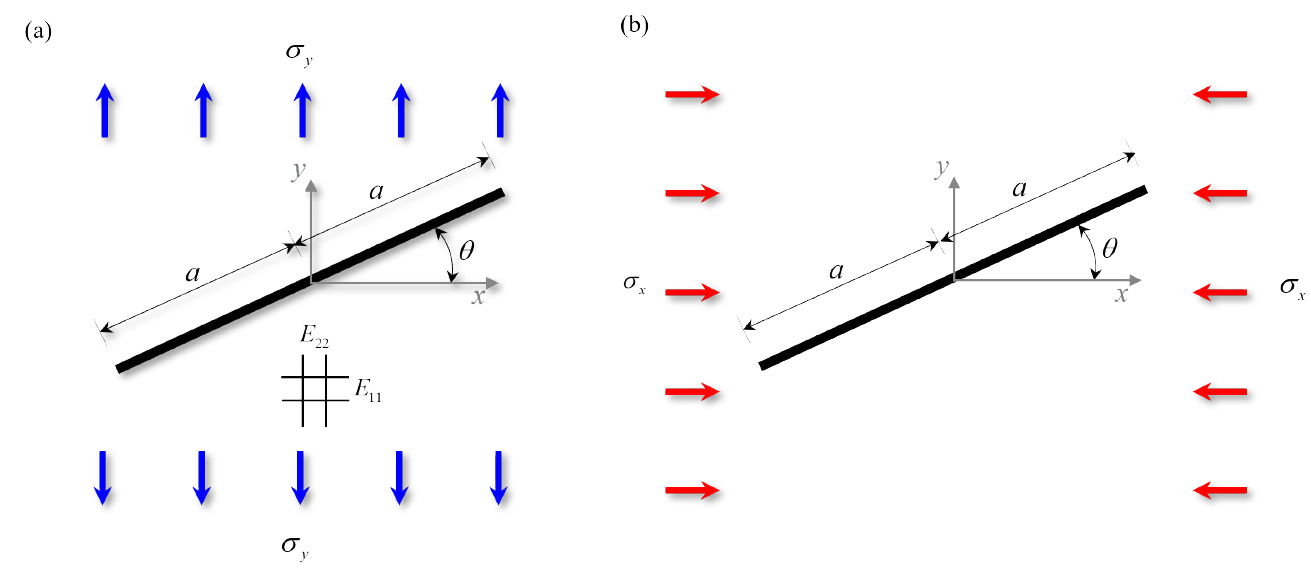}
	\caption{Inclined straight crack in an infinite domain under 
		(a) remote tensile loading $\sigma_y$, and 
		(b) remote compression loading $\sigma_x$.}
	\label{fig:CPT4_slant_tension_compression}
\end{figure}
In this subsection, an inclined straight crack in an infinite domain subjected to remote tensile loading is first analyzed, as shown in Fig.~\ref{fig:CPT4_slant_tension_compression}(a). This example is used to assess the capability of the proposed BBML framework in predicting mixed-mode fracture parameters.  Different elastic materials are considered in order to examine the performance of the proposed BBML method for both isotropic and orthotropic elasticity.

Five elastic materials are used in this study,
with their prescribed dimensionless parameters listed in
Table~\ref{tab:elastic_materials}.
Mat.~1 is an isotropic elastic material, whereas
Mat.~2--Mat.~5 are orthotropic elastic materials.
For the orthotropic cases, only $E_{11}$ is varied, while
the remaining material parameters are kept fixed. For the orthotropic elastic cases, the piezoelectric
fundamental solutions presented in
Section~\ref{subsec:BIE_piezo} are specialized to elasticity
by setting the piezoelectric coupling coefficients to zero
and retaining only the mechanical components.

\begin{table}[pos=htbp]
	\centering
	\caption{Dimensionless material parameters used for the elastic crack examples. 
		For the orthotropic materials, only $E_{11}$ varies among Mat.~2--Mat.~5, while the remaining parameters are fixed.}
	\label{tab:elastic_materials}
	\renewcommand{\arraystretch}{1.25}
	\begin{tabular*}{0.95\textwidth}{@{\extracolsep{\fill}}ccccc}
		\hline
		\multicolumn{1}{c}{Isotropic} 
		& \multicolumn{4}{c}{Orthotropic materials} \\
		\cline{2-5}
		Mat.~1
		& Mat.~2 & Mat.~3 & Mat.~4 & Mat.~5 \\
		\hline
		$E=1$ 
		& $E_{11}=10$  & $E_{11}=20$  & $E_{11}=50$  & $E_{11}=100$ \\
		$\nu=0.3$ 
		&              &              &              &              \\
		\cline{2-5}
		& $E_{22}=8$ 
		& $E_{33}=6$ 
		& $\nu_{12}=0.1$ 
		& $\nu_{23}=0.2$ \\
		& $\nu_{13}=0.3$ 
		& $\mu_{12}=4$ 
		& $\mu_{23}=5$ 
		& $\mu_{13}=6$ \\
		\hline
	\end{tabular*}
\end{table}

For an inclined crack in an infinite domain under remote tensile stress $\sigma_y$, the analytical SIFs are given by~\cite{BANKSSILLS20052328}
\begin{equation}
	K_{\mathrm{I}}
	=
	\sigma \sqrt{\pi a}\,\cos^2\theta,
	\qquad
	K_{\mathrm{II}}
	=
	\sigma \sqrt{\pi a}\,\sin\theta\cos\theta,
	\label{eq:inclined_crack_SIF}
\end{equation}
where $a$ is the half crack-length and $\theta$ denotes the angle between the crack-line and the  $x$ direction. 
For the present crack configuration, the corresponding normalized SIFs are independent of the elastic constants.

\begin{figure}[pos=htbp]
	\centering
	\includegraphics[scale=0.9]{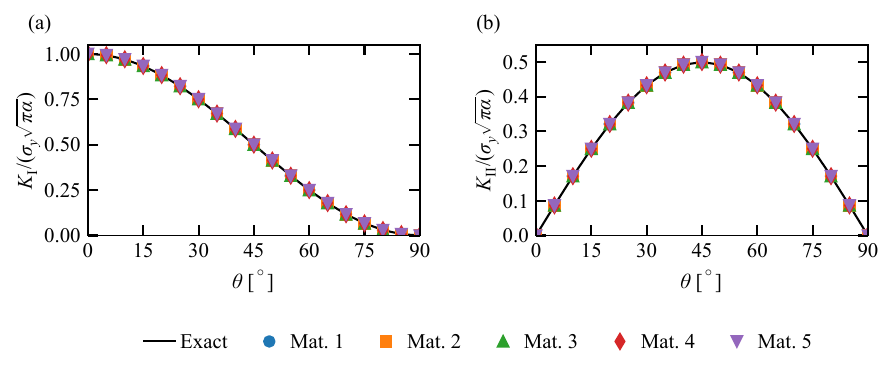}
	\caption{Normalized SIFs for an inclined straight crack in an infinite domain under remote tensile loading for different materials: 
		(a) $K_{\mathrm{I}}/(\sigma_y\sqrt{\pi a})$ and 
		(b) $K_{\mathrm{II}}/(\sigma_y\sqrt{\pi a})$.		The exact solutions are obtained from Eq.~\eqref{eq:inclined_crack_SIF}.}
	\label{fig:CPT4_SIF_slant_tension}
\end{figure}

Figure~\ref{fig:CPT4_SIF_slant_tension} shows the normalized SIFs computed for the five elastic materials. 
The numerical results for both $K_{\mathrm{I}}$ and $K_{\mathrm{II}}$ agree excellently with the analytical solutions in Eq.~\eqref{eq:inclined_crack_SIF}. 
For all cases considered, the relative errors remain approximately on the order of $5\times 10^{-5}$.

These results demonstrate that the proposed BBML framework can accurately predict the mixed-mode SIFs for inclined cracks in infinite domains. 
The agreement observed for both isotropic and orthotropic materials further confirms that the proposed method correctly preserves the material-independent character of the analytical SIFs in Eq.~\eqref{eq:inclined_crack_SIF}.

\subsection{Inclined straight crack in an infinite domain under remote compression}

In this example, an inclined straight crack in an infinite domain
subjected to remote compression in the $x$-direction is considered,
as shown in Fig.~\ref{fig:CPT4_slant_tension_compression}(b).
The frictional contact loss defined in Eq.~\eqref{eq:loss_contact}
is used to enforce unilateral contact and Coulomb friction
on the crack-faces.
The purpose is to validate the proposed contact formulation
against the analytical solution for frictional crack-face contact
in an isotropic elastic material.

Under remote compression, the crack-faces tend to close,
and the normal COD is suppressed.
For an inclined crack, however, the remote compressive stress
also induces a tangential component along the crack-faces.
If this tangential component exceeds the frictional resistance,
relative sliding occurs and a non-zero Mode-II SIF is generated.

For an inclined crack in an infinite isotropic domain under
compression in the $x$-direction, the normalized Mode-II SIF
under frictional contact is given by~\cite{rodriguez2019crack}
\begin{equation}
	\frac{K_{\mathrm{II}}}{\sigma_x\sqrt{\pi a}}
	=
	\max\left[
	\sin\theta
	\left(
	\cos\theta-\mu_f\sin\theta
	\right),
	0
	\right],
	\label{eq:KII_compression_friction}
\end{equation}
where $\sigma_x$ is the magnitude of the remote compressive stress,
$a$ is the crack half-length, $\theta$ is the crack inclination
angle measured from the $x$-axis, and $\mu_f$ is the friction
coefficient.
The operator $\max[\cdot,0]$ accounts for the sticking regime,
in which the frictional resistance is sufficient to suppress
sliding and therefore $K_{\mathrm{II}}$ vanishes.

For the frictionless case, Eq.~\eqref{eq:KII_compression_friction}
reduces to
\begin{equation}
	\frac{K_{\mathrm{II}}}{\sigma_x\sqrt{\pi a}}
	=
	\sin\theta\cos\theta,
	\qquad \mu_f=0.
	\label{eq:KII_compression_frictionless}
\end{equation}
Thus, any inclined crack with $0^\circ<\theta<90^\circ$
exhibits a non-zero Mode-II SIF, with the maximum value
occurring at $\theta=45^\circ$.

From Eq.~\eqref{eq:KII_compression_friction}, sliding is
suppressed when
\begin{equation}
	\cos\theta-\mu_f\sin\theta \leq 0,
\end{equation}
or equivalently, for $0^\circ<\theta\leq90^\circ$,
\begin{equation}
	\mu_f \geq \cot\theta.
	\label{eq:mu_crit_infinite}
\end{equation}
Therefore, the critical friction coefficient required to suppress
sliding is $\mu_{\mathrm{crit}}=\cot\theta$.

\added{For this elastic compression example, the BIE, contact, and friction-direction loss weights are fixed at $w_{\mathrm{BIE}}=w_{\mathrm{c}}=w_{\mathrm{d}}=1$ throughout training.}

\begin{figure}[pos=htbp]
	\centering
	\includegraphics[scale=0.9]{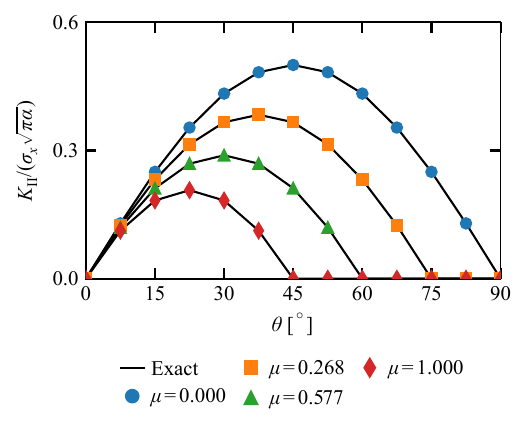}
	\caption{Normalized Mode-II SIF for an inclined straight crack
		in an infinite isotropic elastic domain under remote
		compressive loading in the $x$-direction.
		The exact solutions are obtained from Eq.~\eqref{eq:KII_compression_friction}.}
	\label{fig:CPT4_SIF_slant_compression_iso}
\end{figure}

Four friction angles, $\varphi=0^\circ$, $15^\circ$, $30^\circ$,
and $45^\circ$, are considered.
They correspond to the friction coefficients
$\mu_f=\tan\varphi=0$, $0.268$, $0.577$, and $1.0$, respectively.
The normalized values of $K_{\mathrm{II}}$ computed by the
proposed BBML framework for different crack inclination angles
and friction coefficients are shown in
Fig.~\ref{fig:CPT4_SIF_slant_compression_iso}.
The numerical results agree closely with the analytical
solution in Eq.~\eqref{eq:KII_compression_friction}.

As expected, $K_{\mathrm{II}}$ decreases as the friction
coefficient increases.
For example, when $\mu_f=0.268$, the critical angle is
approximately
$\theta_c=\arctan(1/0.268)\approx75^\circ$,
and the computed $K_{\mathrm{II}}$ becomes zero for angles
larger than this value.
Similarly, for $\mu_f=0.577$, sliding is suppressed for
$\theta\gtrsim60^\circ$, while for $\mu_f=1.0$, the critical
angle becomes $\theta_c=45^\circ$.
This agrees well with the analytical condition
$\mu_f\geq\cot\theta$.

The results also show that the angle corresponding to the
maximum $K_{\mathrm{II}}$ shifts toward smaller crack inclination
angles as the friction coefficient increases.
The peak appears near $\theta=45^\circ$ for $\mu_f=0$,
around $\theta=37.5^\circ$ for $\mu_f=0.268$,
around $\theta=30^\circ$ for $\mu_f=0.577$,
and around $\theta=22.5^\circ$ for $\mu_f=1.0$.
This shift occurs because, under the considered compression,
the normal contact pressure increases with the crack inclination
angle, and therefore the frictional resistance suppresses
sliding more effectively in the large-angle range.

\subsection{A finite plate with an inclined crack under compression loading}
\label{subsec:finite_plate_inclined_crack_compression}

\begin{figure}[pos=htbp]
	\centering
	\includegraphics[scale=0.9]{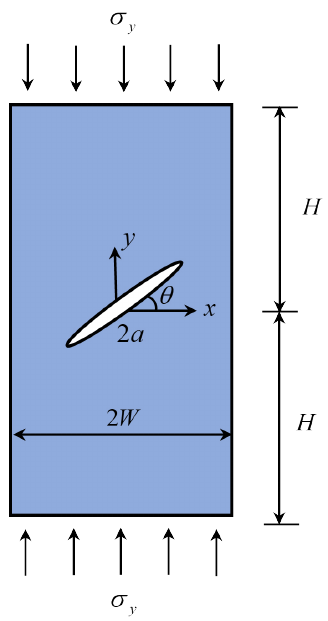}
	\caption{Geometry and uniform compressive loading of a finite
		isotropic elastic plate with a central inclined crack.}
	\label{fig:CPT4_FNT_Inclined_compression}
\end{figure}

\begin{figure}[pos=htbp]
	\centering
	\includegraphics[scale=0.9]
	{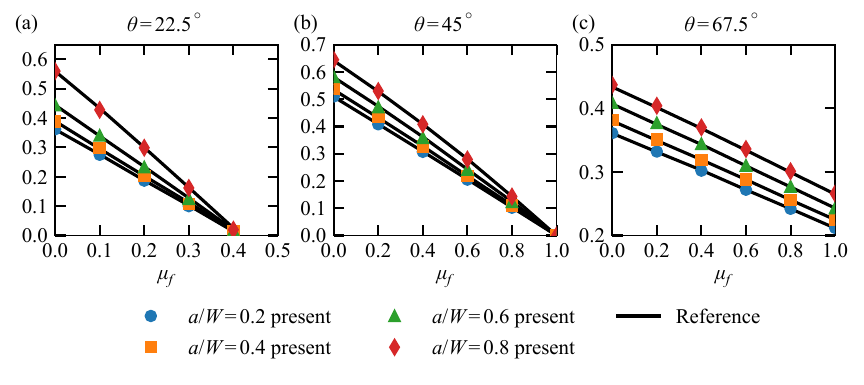}
	\caption{Normalized Mode-II SIFs for a finite plate with a central
		inclined crack under uniform compressive loading:
		(a) $\theta=22.5^\circ$,
		(b) $\theta=45^\circ$, and
		(c) $\theta=67.5^\circ$.
		The normalized crack lengths are
		$2a/H=0.2$, $0.4$, $0.6$, and $0.8$.
		Markers denote the present results, while black solid lines
		denote the reference BEM solutions~\cite{liu1992two}.}
	\label{fig:CPT4_finite_elastic_compression_SIFs}
\end{figure}

We next consider a finite isotropic elastic plate containing a
central inclined crack of length $2a$ under uniform compressive
loading, as illustrated in
Fig.~\ref{fig:CPT4_FNT_Inclined_compression}.
The plate aspect ratio is fixed as $2W/H=1.5$, and the normalized crack
lengths are $2a/H=0.2$, $0.4$, $0.6$, and $0.8$.
Three crack inclination angles,
$\theta=22.5^\circ$, $45^\circ$, and $67.5^\circ$, are investigated.

The hybrid single-domain formulation introduced in
Section~\ref{sec:bbml_formulation} is used for this example.
The CTNN region size is set to $s/a=1.0$, where $s$ is measured
from a crack tip and $a$ is the crack half-length.
Thus, each half of the crack is represented entirely by one
COD-based CTNN extending from the corresponding crack tip to
the crack midpoint.
No additional conventional boundary elements or regular boundary
NNs are used to represent the COD along the crack.

The external boundary is discretized using six discontinuous
quadratic elements on each horizontal edge and twelve on each
vertical edge.
A total of 42 BIE source points is used.
The S2-Quad. strategy is applied to regular segments on the
external boundary.
The boundary NNs have three hidden layers of 16 neurons each
and use the $\tanh$ activation function.
The boundary integrals are evaluated using 36 Gaussian
quadrature points per integration segment.

The frictional contact loss defined in Eq.~\eqref{eq:loss_contact}
enforces unilateral contact and Coulomb friction on the
crack-faces.
The loss weights are fixed as
$w_{\mathrm{BIE}}=w_c=w_d=1$ throughout training.
The crack-face contact and sliding states are determined
during optimization.

For this loading configuration, the crack-faces remain closed,
so that $K_{\mathrm{I}}=0$.
Tangential sliding may nevertheless occur, depending on the crack
inclination angle and the friction coefficient $\mu_f$.
The normalized Mode-II SIF,
$K_{\mathrm{II}}/(\sigma_y\sqrt{\pi a})$,
is therefore used to compare the present results with the
reference solutions~\cite{liu1992two}.

As shown in Fig.~\ref{fig:CPT4_finite_elastic_compression_SIFs},
the present results agree well with the reference solutions
for the considered crack inclination angles and relative crack lengths.
The normalized $K_{\mathrm{II}}$ decreases approximately linearly
as the friction coefficient increases, reflecting the increasing
resistance to crack-face sliding.
For $\theta=22.5^\circ$, $K_{\mathrm{II}}$ approaches zero
when $\mu_f$ is approximately $0.42$,
while for $\theta=45^\circ$, sliding is suppressed at $\mu_f=1$.
For $\theta=67.5^\circ$, $K_{\mathrm{II}}$ remains non-zero
over the investigated friction range.

\section{Numerical examples for linear piezoelectric crack problems}
\label{sec:results_piezo}

Building upon the elastic benchmark examples, the framework is extended to crack problems in linear piezoelectric solids, where mechanical and electric fields are intrinsically coupled. In contrast to purely elastic crack problems, the crack response in piezoelectric materials depends not only on the mechanical loading but also on the electric boundary conditions. This introduces additional complexity in both the field computation and the evaluation of fracture parameters, including the electric displacement intensity factor (EDIF). The piezoelectric fundamental solutions presented in
Section~\ref{subsec:BIE_piezo} are used throughout the
following examples.

The following examples are designed to assess the capability of the proposed BBML framework in handling coupled electromechanical crack problems, with particular emphasis on electric crack-face conditions, dielectric properties, polarization direction, and crack-face contact. As in the elastic benchmark examples, the applied mechanical and electric loads are normalized to unit magnitude unless otherwise specified. For example, $\sigma_y=1$ denotes a unit remote tensile stress, and $D_y=1$ denotes a unit external electric displacement loading. Accordingly, all reported field quantities and fracture parameters are interpreted as normalized responses with respect to the applied loading amplitude.

\noindent\textbf{Material properties}

The mechanical and electric material constants used in the following examples are summarized in Table~\ref{tab:piezo_constants}. 
The elastic constants $c_{ij}$ are expressed in units of $10^{9}\,\mathrm{N/m^2}$, the piezoelectric coefficients $e_{ij}$ in $\mathrm{C/m^2}$, and the dielectric constants $k_{ij}$ in $10^{-9}\,\mathrm{F/m}$. 
To keep the numerical magnitudes of the material coefficients and prescribed boundary data in a convenient range during training, all material constants listed in Table~\ref{tab:piezo_constants}, together with the prescribed mechanical tractions and normal electric displacements, are multiplied by a common factor of $10^{-2}$ in the numerical implementation.

Two sets of PZT-4 material parameters are listed. 
The first one, denoted as PZT-4 Type~1, is used as the default PZT-4 material throughout \added{this study} unless otherwise stated. 
The second one, denoted as PZT-4 Type~2, is introduced only for comparison with reference solutions that adopt this particular set of material constants. 
In addition, PZT-5H is also considered in some numerical examples.

\begin{table}[pos=htbp]
	\centering
	\caption{Material property parameters of PZT-4 Type~1, PZT-4 Type~2, and PZT-5H~\cite{rodriguez2019crack}.}
	\setlength{\tabcolsep}{6pt}
	\renewcommand{\arraystretch}{1.15}
	\begin{tabular}{c c c c}
		\toprule
		Material 
		& \begin{tabular}[c]{@{}c@{}}Elastic constants $c_{ij}$\\ $(10^{9}\ \mathrm{N/m^2})$\end{tabular}
		& \begin{tabular}[c]{@{}c@{}}Piezoelectric constants $e_{ij}$\\ $(\mathrm{C/m^2})$\end{tabular}
		& \begin{tabular}[c]{@{}c@{}}Dielectric constants $\kappa_{ij}$\\ $(10^{-9}\ \mathrm{F/m})$\end{tabular} \\
		\midrule
		
		\begin{tabular}[c]{@{}c@{}}
			PZT-4\\
			Type~1
		\end{tabular}
		&
		\begin{tabular}[t]{@{}l@{}}
			$c_{11}=139$\\
			$c_{13}=74.3$\\
			$c_{33}=113$\\
			$c_{44}=25.6$
		\end{tabular}
		&
		\begin{tabular}[t]{@{}l@{}}
			$e_{31}=-6.98$\\
			$e_{33}=13.84$\\
			$e_{15}=13.44$
		\end{tabular}
		&
		\begin{tabular}[t]{@{}l@{}}
			$\kappa_{11}=6.00$\\
			$\kappa_{33}=5.47$
		\end{tabular}
		\\
		\midrule
		
		\begin{tabular}[c]{@{}c@{}}
			PZT-4\\
			Type~2
		\end{tabular}
		&
		\begin{tabular}[t]{@{}l@{}}
			$c_{11}=139$\\
			$c_{13}=74.3$\\
			$c_{33}=115$\\
			$c_{44}=25.6$
		\end{tabular}
		&
		\begin{tabular}[t]{@{}l@{}}
			$e_{31}=-5.20$\\
			$e_{33}=15.10$\\
			$e_{15}=12.70$
		\end{tabular}
		&
		\begin{tabular}[t]{@{}l@{}}
			$\kappa_{11}=6.461$\\
			$\kappa_{33}=5.620$
		\end{tabular}
		\\
		\midrule
		
		PZT-5H
		&
		\begin{tabular}[t]{@{}l@{}}
			$c_{11}=126$\\
			$c_{13}=84.1$\\
			$c_{33}=117$\\
			$c_{44}=23.0$
		\end{tabular}
		&
		\begin{tabular}[t]{@{}l@{}}
			$e_{31}=-6.50$\\
			$e_{33}=23.30$\\
			$e_{15}=17.44$
		\end{tabular}
		&
		\begin{tabular}[t]{@{}l@{}}
			$\kappa_{11}=15.03$\\
			$\kappa_{33}=13.00$
		\end{tabular}
		\\
		\bottomrule
	\end{tabular}
	\label{tab:piezo_constants}
\end{table}

\subsection{Straight crack in an infinite piezoelectric domain}

\begin{figure}[pos=htbp]
	\centering
	\includegraphics[scale=0.7]{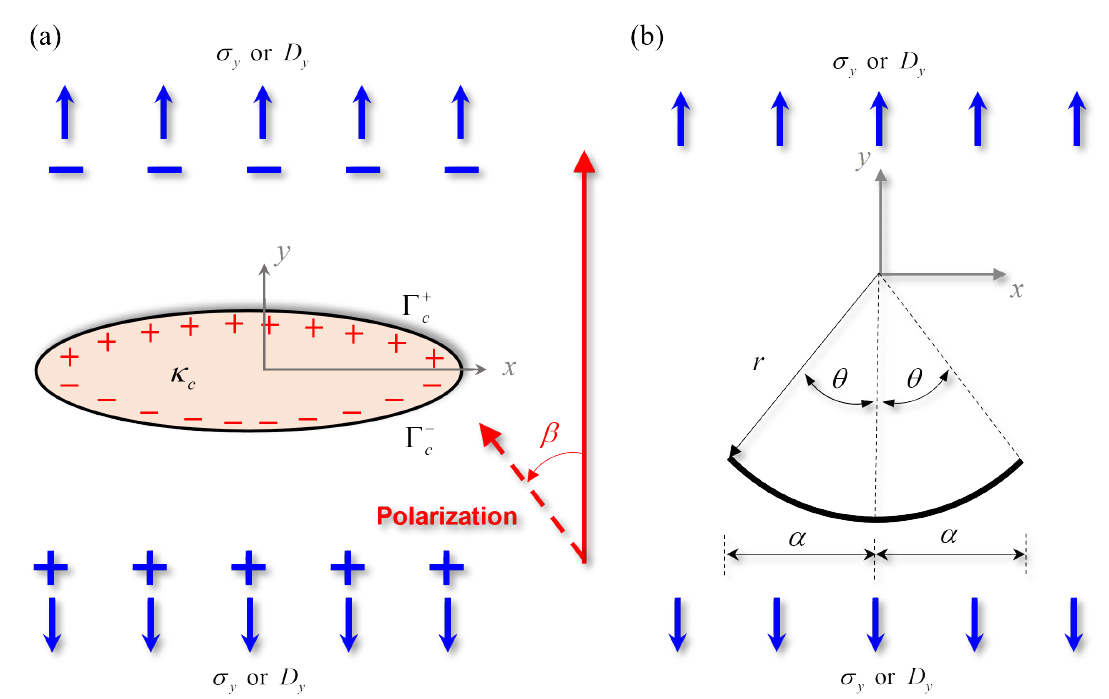}
	\caption{Piezoelectric crack models in an infinite domain under remote tensile loading or remote electric displacement loading: 
		(a) straight piezoelectric crack and 
		(b) curved piezoelectric crack.}
	\label{fig:CPT4_crack_piezo_modell}
\end{figure}

Analogous to the elastic case, the first piezoelectric benchmark example considers a straight central crack in an infinite domain subjected to remote tensile stress $\sigma_y$ and/or remote electric displacement $D_y$. PZT-4 Type~1 is used in this example.
This configuration represents the simplest coupled electromechanical crack problem and admits analytical solutions for the fracture parameters, as well as for the CODs and electric potential jump.

For a straight crack of length $2a$ lying along the $x$-axis
in an infinite piezoelectric domain,
the exact analytical solutions for the tangential and normal
CODs and the electric potential jump
can be expressed as~\cite{wang2003electrical, pan1999piezoBEM}
\begin{equation}
	\begin{aligned}
		\Delta u_t^{\mathrm{exact}}(x)
		&=
		\left[
		F_{11}\tau_{xy}
		+F_{12}\sigma_y
		+F_{13}(D_y-D_n^c)
		\right]\sqrt{a^2-x^2},\\
		\Delta u_n^{\mathrm{exact}}(x)
		&=
		\left[
		F_{21}\tau_{xy}
		+F_{22}\sigma_y
		+F_{23}(D_y-D_n^c)
		\right]\sqrt{a^2-x^2},\\
		\Delta\phi^{\mathrm{exact}}(x)
		&=
		\left[
		F_{31}\tau_{xy}
		+F_{32}\sigma_y
		+F_{33}(D_y-D_n^c)
		\right]\sqrt{a^2-x^2},
		\qquad |x|<a.
	\end{aligned}
	\label{eq:piezo_infinite_crack_COD_exact}
\end{equation}
where $\tau_{xy}$, $\sigma_y$, and $D_y$ denote the remotely
applied shear stress, tensile stress, and electric displacement,
respectively.
The tensile and electric displacement loading conditions
are illustrated in Fig.~\ref{fig:CPT4_crack_piezo_modell}(a).
The coefficients $F_{IJ}$, with $I,J=1,2,3$, are the components
of the electromechanical compliance matrix
$\mathbf F=2\operatorname{Re}(\mathbf B)$,
where $\mathbf B$ is the complex material matrix defined in
Section~\ref{subsec:BIE_piezo}.
The quantity $D_n^c$ is the uniform electric displacement
inside the crack along the common normal
$\mathbf n_c$, taken in the positive $y$-direction.
Thus, $D_n^c=D_n^-=-D_n^+$, consistently with
Section~\ref{subsec:electrical_crack_face_conditions}.

The exact values of the SIFs and EDIF are~\cite{wang2003electrical,pan1999piezoBEM}
\begin{equation}
	\begin{aligned}
		K_{\mathrm I}^{\mathrm{exact}}
		&= \sigma_y\sqrt{\pi a},\\
		K_{\mathrm{II}}^{\mathrm{exact}}
		&= \tau_{xy}\sqrt{\pi a},\\
		K_{\mathrm{IV}}^{\mathrm{exact}}
		&= (D_y-D_n^c)\sqrt{\pi a}.
	\end{aligned}
	\label{eq:piezo_infinite_crack_SIF_exact}
\end{equation}

For an impermeable crack, $D_n^c=0$.
For a permeable crack, the condition $\Delta\phi=0$ gives
\begin{equation}
	D_n^c
	=
	D_y
	+
	\frac{F_{31}\tau_{xy}+F_{32}\sigma_y}{F_{33}}.
	\label{eq:piezo_infinite_crack_D0_permeable}
\end{equation}
For a semipermeable crack, substituting
Eq.~\eqref{eq:piezo_infinite_crack_COD_exact}
into Eq.~\eqref{eq:semi_permeable_crack} gives
\begin{equation}
	D_n^c
	=
	-\kappa_c
	\frac{
		F_{31}\tau_{xy}
		+F_{32}\sigma_y
		+F_{33}(D_y-D_n^c)
	}{
		F_{21}\tau_{xy}
		+F_{22}\sigma_y
		+F_{23}(D_y-D_n^c)
	},
	\label{eq:piezo_infinite_crack_D0_exact}
\end{equation}
where $\kappa_c$ denotes the dielectric permittivity of the material filling the crack.

The numerical setup follows that used for the elastic crack problem in Section~\ref{sec:results_elastic}.
The crack-face is discretized in the same manner, and the near-tip CODs and electric potential jump are represented by the CTNNs.
This example is used to verify the accuracy of the proposed BBML framework for coupled piezoelectric crack problems before considering complex crack geometries, contact problems, and finite-domain configurations.

\subsubsection{Effects of the electric crack-face conditions}

\begin{figure}[pos=htbp]
	\centering
	\includegraphics[scale=0.9]{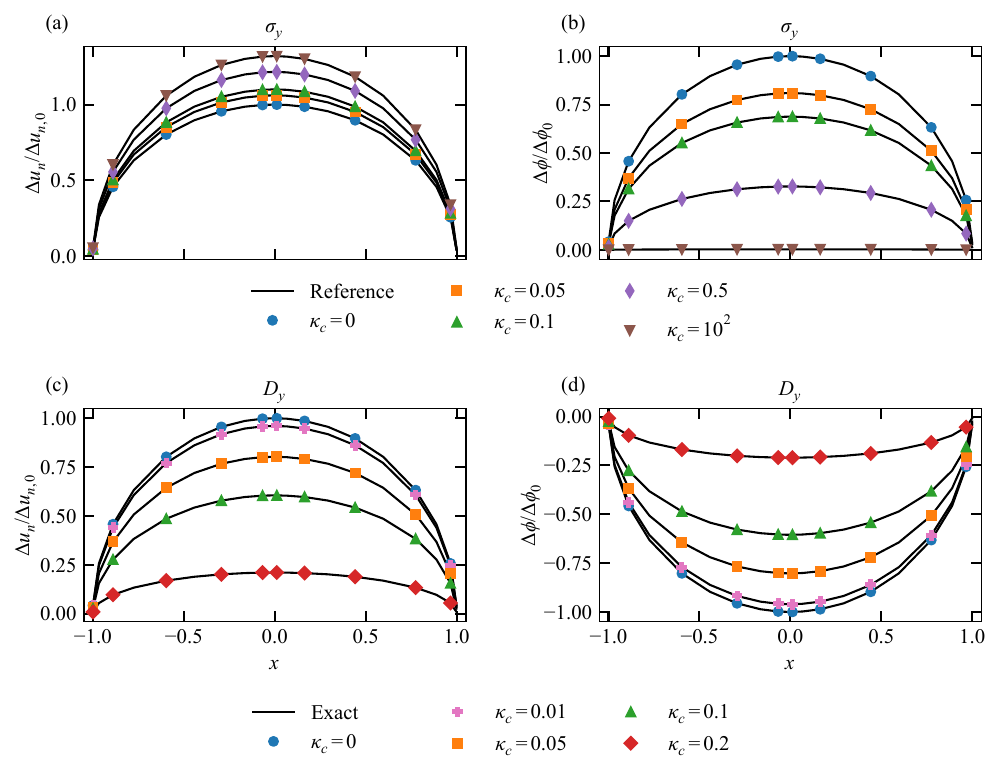}
	\caption{Normalized COD and electric potential jump for a straight piezoelectric crack in an infinite domain under different electric crack-face conditions:
		(a) $\Delta u_n/\Delta u_{n,0}$ under remote tensile loading $\sigma_y$,
		(b) $\Delta\phi/\Delta\phi_0$ under remote tensile loading $\sigma_y$,
		(c) $\Delta u_n/\Delta u_{n,0}$ under remote electric displacement $D_y$, and
		(d) $\Delta\phi/\Delta\phi_0$ under remote electric displacement $D_y$.
		The exact solutions are obtained from Eq.~\eqref{eq:piezo_infinite_crack_COD_exact}.}
	\label{fig:CP4_infinite_piezo_COD}
\end{figure}

Figure~\ref{fig:CP4_infinite_piezo_COD} shows the normalized COD and electric potential jump for different electric crack-face conditions.
The quantities $\Delta u_n/\Delta u_{n,0}$ and $\Delta\phi/\Delta\phi_0$ are normalized by the maximum values of the corresponding impermeable solutions.
Figures~\ref{fig:CP4_infinite_piezo_COD}(a) and (b) correspond to pure remote tensile loading \(\sigma_y\), while Figs.~\ref{fig:CP4_infinite_piezo_COD}(c) and (d) correspond to pure remote electric displacement loading \(D_y\). For the impermeable, permeable, and semipermeable crack-face conditions, the numerical results show excellent agreement with the exact analytical solutions obtained from Eq.~\eqref{eq:piezo_infinite_crack_COD_exact}. Table~\ref{tab:CP4_infinite_piezo_SIF_EDIF} further compares the normalized values of $K_{\mathrm I}$ and $K_{\mathrm{IV}}$ under these two loading conditions with the exact analytical solutions, demonstrating the high accuracy of the present results.

\begin{table}[pos=htbp]
	\centering
	\small
	\setlength{\tabcolsep}{4pt}
	\caption{Comparison of the present and exact values of
		the normalized SIFs and EDIF
		for different loading conditions and crack permittivities. The exact solutions are obtained from Eq.~\eqref{eq:piezo_infinite_crack_SIF_exact}.}
	\label{tab:CP4_infinite_piezo_SIF_EDIF}
	\begin{tabular}{@{}ccccc@{\hspace{12pt}}ccccc@{}}
		\toprule
		\multicolumn{5}{c}{
			\shortstack{Remote tensile loading\\($D_y=0$)}
		}
		& \multicolumn{5}{c}{
			\shortstack{Remote electric displacement\\loading ($\sigma_y=0$)}
		} \\
		\cmidrule(lr){1-5}
		\cmidrule(lr){6-10}
		& \multicolumn{2}{c}{$K_{\mathrm I}/(\sigma_y\sqrt{\pi a})$}
		& \multicolumn{2}{c}{$K_{\mathrm{IV}}/(\sigma_y\sqrt{\pi a})$}
		&
		& \multicolumn{2}{c}{$K_{\mathrm I}/(D_y\sqrt{\pi a})$}
		& \multicolumn{2}{c}{$K_{\mathrm{IV}}/(D_y\sqrt{\pi a})$} \\
		\cmidrule(lr){2-3}
		\cmidrule(lr){4-5}
		\cmidrule(lr){7-8}
		\cmidrule(lr){9-10}
		$\kappa_c$ & Exact & Present & Exact & Present
		& $\kappa_c$ & Exact & Present & Exact & Present \\
		\midrule
		0    & 1.0000 & 1.0001 & 0.0000 & 0.0000
		& 0    & 0.0000 & 0.0000 & 1.0000 & 1.0001 \\
		0.05 & 1.0000 & 1.0001 & 0.0483 & 0.0483
		& 0.01 & 0.0000 & 0.0000 & 0.9605 & 0.9606 \\
		0.10 & 1.0000 & 1.0001 & 0.0791 & 0.0791
		& 0.05 & 0.0000 & 0.0000 & 0.8026 & 0.8027 \\
		0.50 & 1.0000 & 1.0001 & 0.1704 & 0.1704
		& 0.10 & 0.0000 & 0.0000 & 0.6052 & 0.6053 \\
		100  & 1.0000 & 1.0001 & 0.2526 & 0.2527
		& 0.20 & 0.0000 & 0.0000 & 0.2104 & 0.2104 \\
		\bottomrule
	\end{tabular}
\end{table}

Under pure remote tensile loading $\sigma_y$, the COD increases as $\kappa_c$ increases, as shown in Fig.~\ref{fig:CP4_infinite_piezo_COD}(a).

In this loading case, the crack opening is primarily driven by the applied mechanical tension.
However, because of the direct piezoelectric effect, the tensile strain field also induces an electric field through the following coupling relation

\begin{equation}
	D_y
	=
	e_{31}\varepsilon_x
	+
	e_{33}\varepsilon_y
	+
	\kappa_{33}E_y .
	\label{eq:direct_piezoelectric_effect_Dy}
\end{equation}

For small $\kappa_c$, the crack behaves close to an impermeable crack, and the electricly induced field can hardly be transmitted through the crack.
This produces a stronger electric constraint on the mechanically driven opening.
As $\kappa_c$ increases, the mechanical opening increases toward the permeable solution.

At the same time, Fig.~\ref{fig:CP4_infinite_piezo_COD}(b) shows that the electric potential jump decreases monotonically with increasing $\kappa_c$.
This follows directly from Eq.~\eqref{eq:semi_permeable_crack}.
A larger permittivity allows a given normal electric displacement across the crack to be sustained with a smaller potential jump for a given crack opening.
Therefore, as the crack-face conditions approach the permeable limit, $\Delta\phi$ tends to zero.

A different trend is observed under pure remote electric displacement loading $D_y$.
As shown in Fig.~\ref{fig:CP4_infinite_piezo_COD}(c), the electricly induced crack opening decreases as $\kappa_c$ increases. In this case, the crack opening is not produced by an applied mechanical tensile stress, but by the converse piezoelectric effect.
The imposed electric displacement generates a local electric field, which induces mechanical strain and hence a crack opening response. For the impermeable limit, the normal electric displacement on the crack-faces is zero. The electric displacement field is therefore redistributed around the crack, producing a strong electric-field concentration near the crack-tip. This local electric-field concentration induces a relatively large crack opening through the converse piezoelectric coupling.

As $\kappa_c$ increases, a larger normal electric displacement can be sustained across the crack.
Consequently, the crack-tip electric field concentration is reduced, and the converse-piezoelectric opening effect becomes weaker. In the permeable limit, the electric potential is continuous across the crack-faces~\cite{zhang2026novel}, so the crack no longer introduces a potential discontinuity.
Therefore, the mechanically induced crack opening under pure $D_y$ loading tends to zero in the permeable limit.

The electric potential jump under remote $D_y$, shown in Fig.~\ref{fig:CP4_infinite_piezo_COD}(d), follows the same limiting behavior.
For the impermeable crack $\kappa_c = 0$, the normal electric displacement on the crack-faces is zero, while a finite potential jump can develop.
As $\kappa_c$ increases, the dielectric transmission capability of the open crack increases and the magnitude of $\Delta\phi$ decreases.
In the permeable limit $\kappa_c \to \infty$, $\Delta\phi$ vanishes, consistent with the electric potential continuity condition.

Overall, the opposite trends of $\Delta u_n$ under $\sigma_y$ and $D_y$ loading reflect the different driving mechanisms.
Under mechanical tension, the crack is opened directly by the applied stress, and increasing $\kappa_c$ leads to a larger opening.
Under electric displacement loading, the crack opening is generated indirectly by electric field concentration and the converse piezoelectric effect; increasing $\kappa_c$ weakens this concentration, so the induced opening decreases and vanishes in the permeable limit.

\subsubsection{Effect of the polarization direction}
\label{subsubsec:effect_polarization_direction}

\begin{figure}[pos=htbp]
	\centering
	\includegraphics[scale=0.9]{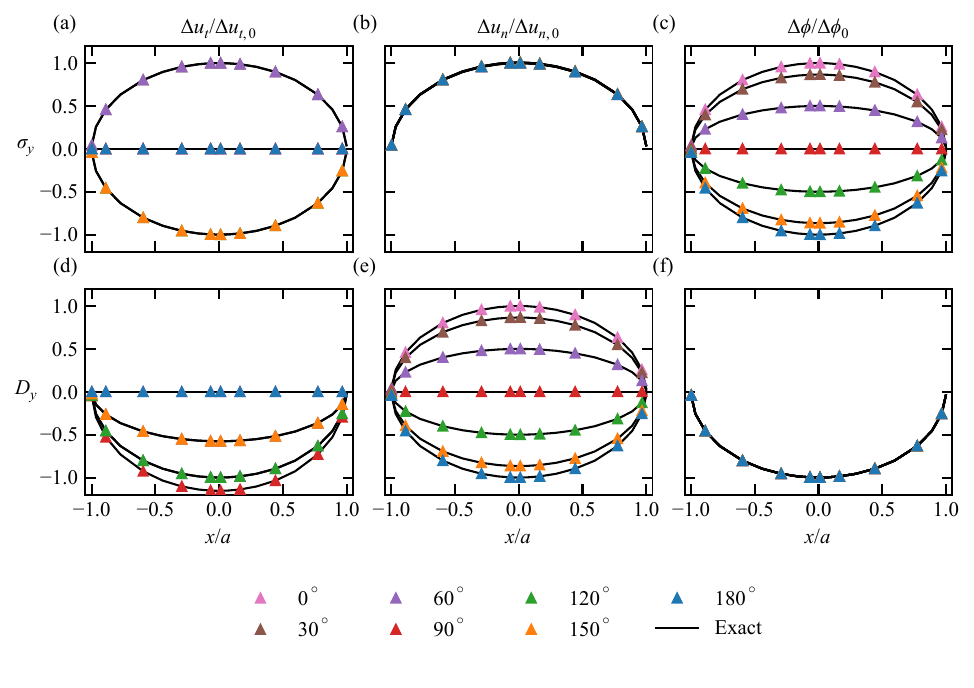}
	\caption{Effects of the polarization direction on the normalized crack CODs and electric potential jump for a straight crack in an infinite piezoelectric domain: 
		(a) Normalized tangential COD under remote tensile loading $\sigma_y$, 
		(b) normalized normal COD under remote tensile loading $\sigma_y$, 
		(c) normalized electric potential jump under remote tensile loading $\sigma_y$, 
		(d) normalized tangential COD under remote electric displacement $D_y$, 
		(e) normalized normal COD under remote electric displacement $D_y$, and 
		(f) normalized electric potential jump under remote electric displacement $D_y$.		The exact solutions are obtained from Eq.~\eqref{eq:piezo_infinite_crack_COD_exact}.}
	\label{fig:CP4_infinite_piezo_COD_polar}
\end{figure}

The influence of the polarization direction is further investigated for a straight crack embedded in an infinite piezoelectric domain. 
The crack is fixed along the global $x$-axis, while the material polarization direction is rotated in the $x$--$y$ plane by an angle $\beta$. 
The polarization angle is varied from $0^\circ$ to $180^\circ$. 
The normalized tangential COD, normal COD, and electric potential jump are shown in Fig.~\ref{fig:CP4_infinite_piezo_COD_polar} for both remote tensile loading $\sigma_y$ and remote electric displacement loading $D_y$. 
The tangential COD is normalized by its maximum value at $\beta=60^\circ$, whereas the normal COD and electric potential jump are normalized by their corresponding maximum values at $\beta=0^\circ$.

The effects of polarization rotation can be understood from the transformed
piezoelectric constitutive relations. The constitutive equations for the
unrotated material are given in Eq.~\eqref{eq:piezo_matrix}. After rotation
of the polarization direction by an angle $\beta$, the constitutive relations
in the global coordinate system become~\cite{holzapfel2002nonlinear}
\begin{equation}
	\begin{bmatrix}
		\sigma_{xx} \\
		\sigma_{yy} \\
		\sigma_{xy} \\
		D_x \\
		D_y
	\end{bmatrix}
	=
	\mathbf{M}^{(\beta)}
	\begin{bmatrix}
		\varepsilon_{xx} \\
		\varepsilon_{yy} \\
		\gamma_{xy} \\
		E_x \\
		E_y
	\end{bmatrix},
	\label{eq:piezo_constitutive_rotated}
\end{equation}
where
\begin{equation}
	\mathbf{M}^{(\beta)}
	=
	\begin{bmatrix}
		c_{11}^{(\beta)} & c_{13}^{(\beta)} & c_{15}^{(\beta)}
		& -e_{14}^{(\beta)} & -e_{31}^{(\beta)} \\
		c_{13}^{(\beta)} & c_{33}^{(\beta)} & c_{35}^{(\beta)}
		& -e_{34}^{(\beta)} & -e_{33}^{(\beta)} \\
		c_{15}^{(\beta)} & c_{35}^{(\beta)} & c_{55}^{(\beta)}
		& -e_{15}^{(\beta)} & -e_{35}^{(\beta)} \\
		e_{14}^{(\beta)} & e_{34}^{(\beta)} & e_{15}^{(\beta)}
		& \kappa_{11}^{(\beta)} & \kappa_{13}^{(\beta)} \\
		e_{31}^{(\beta)} & e_{33}^{(\beta)} & e_{35}^{(\beta)}
		& \kappa_{13}^{(\beta)} & \kappa_{33}^{(\beta)}
	\end{bmatrix}.
	\label{eq:rotated_material_matrix}
\end{equation}
The superscript $(\beta)$ denotes the material coefficients
expressed in the global coordinate system after rotation. These coefficients
are obtained through the standard tensor transformation of the elastic, piezoelectric, and dielectric tensors. After rotation, additional coupling terms, such as $c_{15}^{(\beta)}$, $c_{35}^{(\beta)}$, $e_{14}^{(\beta)}$, $e_{34}^{(\beta)}$, $e_{35}^{(\beta)}$, and $\kappa_{13}^{(\beta)}$, generally become nonzero. 
These terms introduce coupling between the global normal loading, shear deformation, and electric response in the crack coordinate system.

Equations~\eqref{eq:piezo_constitutive_rotated} and \eqref{eq:rotated_material_matrix} indicate that changing the polarization angle modifies not only the effective elastic constants, but also the effective piezoelectric and dielectric couplings. 
Consequently, a remote normal mechanical or electric loading can induce both normal and tangential crack CODs.

As shown in Fig.~\ref{fig:CP4_infinite_piezo_COD_polar},
the numerical results agree closely with the exact solutions
obtained from Eq.~\eqref{eq:piezo_infinite_crack_COD_exact}
for all polarization angles considered.
In the figure, the tangential COD is normalized
by its maximum value at $\beta=60^\circ$, while the normal
COD and electric potential jump are normalized
by their respective maximum values at $\beta=0^\circ$.

Under remote tensile loading $\sigma_y$,
Fig.~\ref{fig:CP4_infinite_piezo_COD_polar}(a) shows that the
tangential COD is nearly zero at $\beta=0^\circ$, $90^\circ$,
and $180^\circ$, where the material axes align with the symmetry
directions of the crack problem.
At intermediate polarization angles, material rotation couples
the normal loading to tangential deformation, producing a
nonzero tangential COD.
Its sign changes across $\beta=90^\circ$, consistent with the
mirror symmetry of the material orientations on either side
of this angle about the crack-normal direction.

Figure~\ref{fig:CP4_infinite_piezo_COD_polar}(b) shows that the normal COD remains positive for all polarization angles. 
This is expected because the applied remote tensile stress directly opens the horizontal crack. 
The variation of the normalized COD with $\beta$ is relatively small, indicating that the opening response is dominated by the applied mechanical tension. 

The electric potential jump shown in Fig.~\ref{fig:CP4_infinite_piezo_COD_polar}(c) exhibits a different symmetry. 
It is positive for $\beta=0^\circ$, decreases as the polarization angle approaches $90^\circ$, becomes nearly zero at $\beta=90^\circ$, and changes sign for $\beta>90^\circ$. 
This trend is a direct consequence of the direct piezoelectric effect. 
Under tensile loading, the strain field around the crack induces an electric response through the piezoelectric coupling coefficients. 
When the polarization direction is reversed, the effective piezoelectric coupling changes sign. 
Consequently, the induced electric potential jump also changes sign.

For remote electric displacement loading $D_y$, the response is governed mainly by the converse piezoelectric effect. Figure~\ref{fig:CP4_infinite_piezo_COD_polar}(d) shows that the tangential COD is nearly zero for $\beta=0^\circ$ and $\beta=180^\circ$, whereas its magnitude increases as the polarization angle approaches $\beta=90^\circ$. This behavior is caused by the rotation-induced coupling between the applied electric loading and the shear deformation in the global crack coordinate system.

Figure~\ref{fig:CP4_infinite_piezo_COD_polar}(e) shows that the normal COD induced by $D_y$ decreases from a positive value at $\beta=0^\circ$ to nearly zero at $\beta=90^\circ$, and then becomes negative for $\beta>90^\circ$. This sign reversal reflects the reversal of the effective normal piezoelectric coupling. For polarization angles close to $0^\circ$, the applied electric displacement induces a positive crack-normal strain and tends to open the crack. As the polarization direction is rotated toward $90^\circ$, the effective normal coupling is weakened. Beyond $90^\circ$, the effective coupling changes sign, and the electricly induced normal COD becomes negative. 

It should be noted that, in the present polarization study, the crack-faces are treated as traction-free open faces and the unilateral contact loss is not activated. Therefore, a negative value of the normal COD should not be interpreted as physical interpenetration of the crack-faces, but rather as an indication that the electric loading tends to close the crack. If crack-face contact were included, the contact constraint would enforce a non-negative normal opening displacement, and the negative COD would be replaced by a contact state.

Finally, Fig.~\ref{fig:CP4_infinite_piezo_COD_polar}(f) shows that, in the normalized results, the electric potential jump under remote $D_y$ is only weakly affected by the polarization angle. This indicates that the electric response under prescribed remote electric displacement is mainly controlled by the applied electric loading itself, while the rotation-induced change of the effective dielectric and piezoelectric coefficients has only a secondary influence on the normalized potential jump. 

Overall, the study of the polarization direction demonstrates that the proposed BBML framework can capture the anisotropic electromechanical coupling of piezoelectric crack problems. For remote tensile loading, the polarization angle mainly affects the induced electric potential jump and the tangential COD, while the normal COD remains dominated by the applied mechanical tension. 
For remote electric displacement loading, the polarization angle strongly controls the sign and magnitude of the mechanically induced crack CODs, confirming that the electricly driven crack response is highly sensitive to the orientation of the piezoelectric coupling.

\subsection{Inclined straight crack in an infinite piezoelectric domain under remote compression}
\label{subsec:inclined_piezo_crack_compression}

The proposed BBML framework is further examined for an inclined
straight crack in an infinite piezoelectric domain under remote
compression loading.
Unlike the preceding tensile cases, this problem involves
crack-face closure and frictional sliding.
The mechanical contact and electric crack-face conditions
defined in Eqs.~\eqref{eq:loss_contact}--\eqref{eq:electric_residual_smooth}
are therefore imposed.
The loss weights are fixed as
$w_{\mathrm{BIE}}=w_c=w_d=w_e=1$ throughout training.
Different crack inclination angles $\theta$ and friction
coefficients $\mu_f$ are considered.
PZT-4 Type~2 is used in this example.

\begin{figure}[pos=htbp]
	\centering
	\includegraphics[scale=0.9]{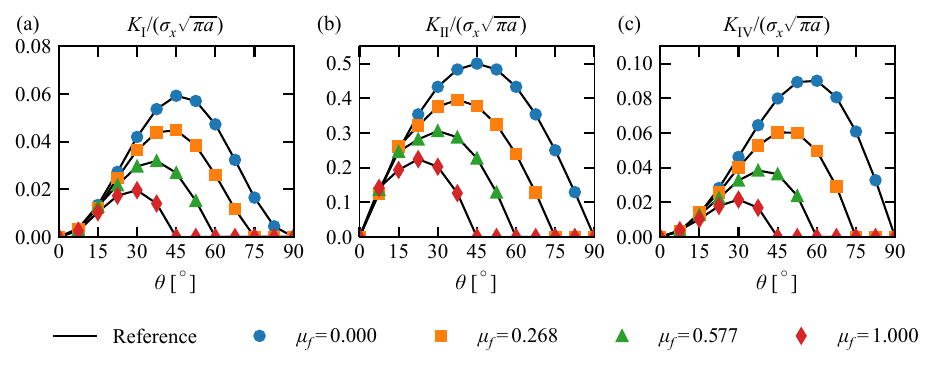}
	\caption{Normalized intensity factors for an inclined straight crack in an infinite piezoelectric domain under remote compression loading in the $x$-direction with different friction coefficients: 
		(a) $K_{\mathrm{I}}/(\sigma_x\sqrt{\pi a})$, 
		(b) $K_{\mathrm{II}}/(\sigma_x\sqrt{\pi a})$, and 
		(c) $K_{\mathrm{IV}}/(\sigma_x \sqrt{\pi a})$. The reference solutions are obtained from~\cite{rodriguez2019crack}.}
	\label{fig:CP4_infinite_piezo_compression_SIF}
\end{figure}

Figure~\ref{fig:CP4_infinite_piezo_compression_SIF} shows the normalized intensity factors $K_{\mathrm{I}}$, $K_{\mathrm{II}}$, and $K_{\mathrm{IV}}$ as functions of the crack inclination angle. 
The mechanical SIFs and the electric displacement intensity factor are normalized by $\sigma_x\sqrt{\pi a}$.
Here, $a$ denotes the half crack-length. 

The present results are in very good agreement with the digitized reference solutions from~\cite{rodriguez2019crack} for all friction coefficients, confirming the accuracy of the proposed contact formulation for the inclined piezoelectric crack problem.

The variations of $K_{\mathrm{I}}$ and $K_{\mathrm{II}}$ are consistent with those observed in the corresponding elastic crack problem.
For the frictionless case, the inclined crack can slide freely once the crack-faces are in contact. 
Consequently, a significant Mode-II component is generated, and $K_{\mathrm{II}}$ reaches its maximum around $\theta=45^\circ$. 
The Mode-I component remains much smaller than $K_{\mathrm{II}}$, but it becomes nonzero for intermediate inclination angles due to the coupling between crack-face contact, sliding, and local crack-tip deformation.

As the friction coefficient increases, both $K_{\mathrm{I}}$ and $K_{\mathrm{II}}$ decrease, following the same trend observed in the elastic contact case. 
For $\mu_f=1.0$, the mechanical SIFs become nearly zero for inclination angles larger than about $45^\circ$, indicating that friction strongly suppresses the crack-tip deformation under compression loading.

The EDIF $K_{\mathrm{IV}}$ exhibits a similar but physically distinct trend. Although no remote electric displacement is applied, a nonzero $K_{\mathrm{IV}}$ is induced by the electromechanical coupling of the piezoelectric material. The mechanical strain and sliding deformation near the inclined crack generate an electric displacement field through the direct piezoelectric effect. 

For the frictionless case, $K_{\mathrm{IV}}$ increases with the inclination angle and reaches its maximum at an angle larger than that of $K_{\mathrm{II}}$, approximately around $\theta=60^\circ$. As the friction coefficient increases, the crack-face sliding is progressively suppressed, and the mechanically induced electric displacement field is also reduced. Consequently, $K_{\mathrm{IV}}$ decreases together with the mechanical SIFs and becomes nearly zero in the sticking-dominated range.

Overall, this example demonstrates that the proposed BBML framework can handle inclined piezoelectric crack problems under compression loading with frictional and electric contact conditions. The mechanical SIFs show contact-controlled behavior consistent with the elastic case, while the induced EDIF reflects the singular electric field generated by piezoelectric coupling during crack-face contact and sliding.

\subsection{Curved crack in an infinite piezoelectric domain under remote tension}
\label{subsec:curved_piezo_crack_tension}

In this subsection, a curved crack in an infinite piezoelectric domain subjected to remote tensile loading is considered.
Unlike the straight crack, the local crack orientation varies continuously along the curved crack. As a result, the local normal opening and tangential sliding responses also vary, and open and contact regions may coexist on the same crack-face.

For this type of mixed-mode crack problems, a denser distribution of collocation points is required along the crack-faces to resolve the transition between open and contact states and to maintain the accuracy of the BIEs.
This can be achieved either by refining the collocation-point distribution directly or by reducing the size of the CTNNs region and introducing more regular boundary elements along the remaining crack-face.
In this example, the CTNNs region is set to $10\%$ of the crack's arc-length, and six discontinuous quadratic boundary elements are introduced along the remaining crack-face.
The boundary quantities on these regular elements are approximated by NNs with two hidden layers containing 10 neurons each, using \textit{Tanh} as the activation function.
This example is therefore used to examine the applicability of the proposed BBML framework to non-straight crack geometries and its capability to capture coexisting open and contact crack-face states. The geometry and loading condition of the curved crack problem are shown in Fig.~\ref{fig:CPT4_crack_piezo_modell}(b).

In this case, both the mechanical contact state and the electric crack-face conditions vary along the curved crack.
The semipermeable condition in Eq.~\eqref{eq:semi_permeable_crack} is imposed on open crack portions, whereas electric potential continuity in Eq.~\eqref{eq:permeable_crack} is enforced on closed crack portions.
This example is therefore used to assess the capability of the proposed BBML formulation to capture the coupled mechanical open/contact transition and the associated transition of electric boundary conditions.

\subsubsection{Sensitivity to the loss weights}
\label{subsubsec:curved_piezo_weight_sensitivity}

The influence of the contact, directional, and electrical loss weights is examined for a fixed value of $\theta=90^\circ$ and a friction coefficient of $\mu_f=0.577$.
The mechanical SIFs are normalized by $\sigma_y\sqrt{\pi a}$, while the EDIF is normalized by $\sigma_y e_{33}c_{33}^{-1}\sqrt{\pi a}$.
For this loading case, the reference normalized values at the left crack-tip are
$K_{\mathrm{II}}/(\sigma_y\sqrt{\pi a})=0.4472$ and
$K_{\mathrm{IV}}/(\sigma_y e_{33}c_{33}^{-1}\sqrt{\pi a})=0.2869$~\cite{rodriguez2019crack}.

The weights $w_c$, $w_d$, and $w_e$ are varied individually, with the other two set to 1.
The BIE loss weight remains equal to 1, and all weights are held fixed during each training run.
Table~\ref{tab:curved_piezo_weight_configurations} lists the ten configurations and compares the resulting normalized intensity factors with the reference values.
The relative errors are calculated using the numerical results before rounding.

\begin{table}[pos=htbp]
	\centering
	\small
	\setlength{\tabcolsep}{5pt}
	\renewcommand{\arraystretch}{1.15}
	\caption{Sensitivity of the normalized Mode-II SIF and EDIF
		at the left crack-tip to the loss weights for
		$\theta=90^\circ$ and $\mu_f=0.577$.}
	\label{tab:curved_piezo_weight_configurations}
	\begin{tabular}{cccccccc}
		\toprule
		Run & $w_c$ & $w_d$ & $w_e$
		& $\dfrac{K_{\mathrm{II}}}{\sigma_y\sqrt{\pi a}}$
		& Error (\%)
		& $\dfrac{K_{\mathrm{IV}}}
		{\sigma_y e_{33}c_{33}^{-1}\sqrt{\pi a}}$
		& Error (\%) \\
		\midrule
		Reference & -- & -- & --
		& 0.4472 & -- & 0.2869 & -- \\
		\midrule
		A & 1   & 1   & 1
		& 0.4481 & 0.2080 & 0.2872 & 0.1046 \\
		B & 0.1 & 1   & 1
		& 0.4482 & 0.2281 & 0.2872 & 0.0976 \\
		C & 10  & 1   & 1
		& 0.4485 & 0.2818 & 0.2873 & 0.1429 \\
		D & 100 & 1   & 1
		& 0.4483 & 0.2482 & 0.2872 & 0.1046 \\
		E & 1   & 0.1 & 1
		& 0.4487 & 0.3242 & 0.2878 & 0.2963 \\
		F & 1   & 10  & 1
		& 0.4482 & 0.2214 & 0.2871 & 0.0697 \\
		G & 1   & 100 & 1
		& 0.4482 & 0.2169 & 0.2873 & 0.1220 \\
		H & 1   & 1   & 0.1
		& 0.4450 & 0.5009 & 0.2850 & 0.6657 \\
		I & 1   & 1   & 10
		& 0.4482 & 0.2147 & 0.2872 & 0.1150 \\
		J & 1   & 1   & 100
		& 0.4378 & 2.0953 & 0.2785 & 2.9383 \\
		\bottomrule
	\end{tabular}
\end{table}

For Runs A--G and I, the relative errors of both intensity factors remain below $0.4\%$.
Run H shows slightly larger errors, while the largest deviations occur in Run J, where the electrical loss weight is increased to 100.
Thus, the computed intensity factors are relatively insensitive to the contact and directional weights within the tested ranges, whereas an excessively large electrical weight reduces their accuracy for this case.

\begin{figure}[pos=htbp]
	\centering
	\includegraphics[scale=0.9]
	{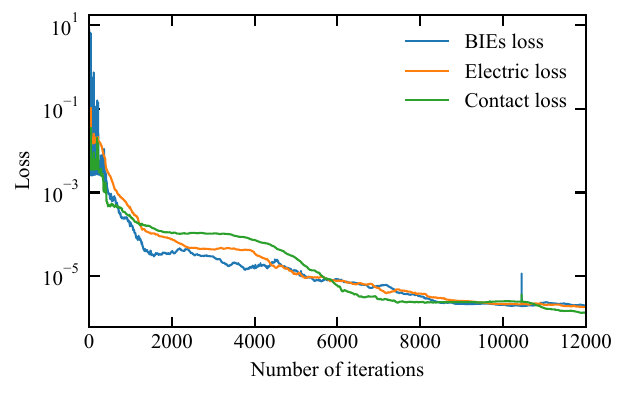}
	\caption{Histories of the unweighted BIE, contact, and electrical
		losses for Run~A ($w_c=w_d=w_e=1$), with
		$\theta=90^\circ$ and $\mu_f=0.577$.}
	\label{fig:contact_weight_loss_history_piezo}
\end{figure}

Figure~\ref{fig:contact_weight_loss_history_piezo} additionally shows
the histories of the three unweighted losses for Run A:
$\mathcal{L}_{\mathrm{BIE}}$,
$\mathcal{L}_{\mathrm{contact}}$, and
$\mathcal{L}_{\mathrm{electric}}$.
The $\mathcal{L}_{\mathrm{dir}}$ remains several orders of magnitude smaller
than the other loss components throughout training and is therefore
omitted from the plot for clarity. It is nevertheless retained in
the training objective.
All four loss components decrease and stabilize during training,
indicating that the BIEs and crack-face conditions are adequately
satisfied.

\subsubsection{Numerical results}

\begin{figure}[pos=htbp]
	\centering
	\includegraphics[scale=0.9]{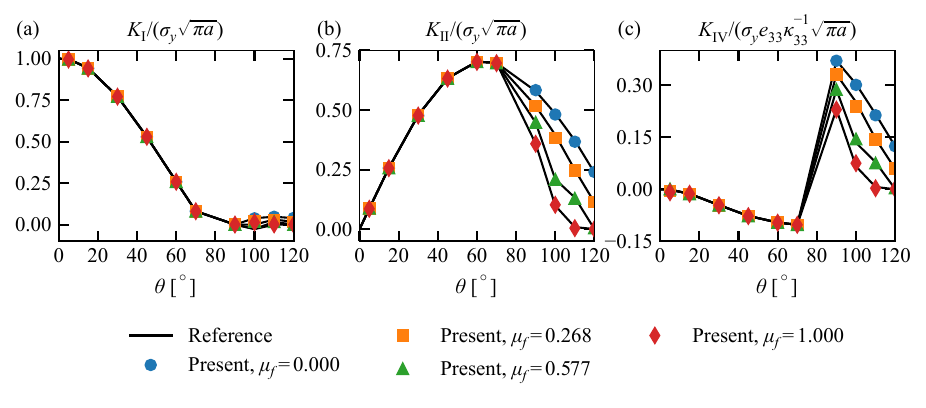}
	\caption{Normalized intensity factors at the left crack-tip for a curved crack in an infinite piezoelectric domain under remote tensile loading with different friction coefficients:
		(a) $K_{\mathrm{I}}/(\sigma_y\sqrt{\pi a})$,
		(b) $K_{\mathrm{II}}/(\sigma_y\sqrt{\pi a})$, and
		(c) $K_{\mathrm{IV}}/(\sigma_y e_{33}c_{33}^{-1}\sqrt{\pi a})$. The reference solutions are obtained from~\cite{rodriguez2019crack}.}
	\label{fig:CP4_curved_piezo_compression_SIF}
\end{figure}
For the following numerical results, all loss weights are set to unity,
$w_{\mathrm{BIE}}=w_c=w_d=w_e=1$, corresponding to Run~A. Figure~\ref{fig:CP4_curved_piezo_compression_SIF} shows the normalized intensity factors at the left crack-tip for different values of the friction coefficient \(\mu_f\).
The mechanical SIFs are normalized by \(\sigma_y\sqrt{\pi a}\), while the EDIF is normalized by \(\sigma_y e_{33}c_{33}^{-1}\sqrt{\pi a}\).

Overall, the computed results show excellent agreement with the reference data digitized from the published figures of Rodriguez et al.~\cite{rodriguez2019crack}.
Only a small discrepancy is observed for \(K_{\mathrm{I}}\) when \(\theta=100^\circ\) and \(\mu_f=1.0\), where the crack response is close to a transition between different contact states.
Except for this local deviation, the numerical results reproduce the reference trends accurately for all considered friction coefficients.

The Mode-I SIF \(K_{\mathrm{I}}\) generally decreases as \(\theta\) increases from \(15^\circ\) to about \(90^\circ\), approaches zero near \(\theta=90^\circ\), and then shows a slight recovery before decreasing again at larger angles.

The Mode-II SIF $K_{\mathrm{II}}$ first increases with $\theta$ and reaches its maximum around $\theta=60^\circ$--$70^\circ$, then decreases for larger angles.
A clear transition appears when $\theta$ exceeds approximately $75^\circ$, where the left crack-tip enters a contact-dominated regime.
In this range, friction has a much stronger influence on $K_{\mathrm{II}}$: the frictionless case gives the largest sliding-mode response, whereas increasing $\mu_f$ suppresses the relative tangential displacement and reduces $K_{\mathrm{II}}$.

The EDIF $K_{\mathrm{IV}}$ exhibits a more complex variation because it is induced indirectly by the mechanical deformation through piezoelectric coupling.
For smaller angles, $K_{\mathrm{IV}}$ is negative.
As $\theta$ increases, the local crack-tip deformation changes from a geometry-dominated opening/sliding state to a contact-sliding-dominated state, and $K_{\mathrm{IV}}$ changes sign.
The rapid variation around $\theta=75^\circ$--$90^\circ$ is therefore closely related to the onset of contact near the left crack-tip.

For the frictionless case, the maximum value of $K_{\mathrm{IV}}$ occurs around $\theta=90^\circ$, which does not coincide with the maximum of $K_{\mathrm{II}}$.
This indicates that the induced EDIF is not governed by the shear mode alone, but by the combined local strain state and piezoelectric coupling near the curved crack-tip.
Increasing the friction coefficient reduces the positive peak of $K_{\mathrm{IV}}$ by restricting crack-face sliding and modifying the local strain field.

Overall, this example confirms that the proposed BBML framework can handle the combined effects of crack curvature, frictional contact, and piezoelectric coupling.
The mechanical SIFs follow the expected contact-controlled trends, while $K_{\mathrm{IV}}$ reflects the electrically induced singular field generated by the local mechanical deformation.
Compared with the inclined straight crack, the curved geometry produces a more pronounced variation of $K_{\mathrm{IV}}$, including a sign change, because the local crack-tip orientation and contact state vary along the crack.

\subsection{A piezoelectric strip with a central crack under combined mechanical and electric loading}
\label{sec:central_cracked_piezo_strip}

This example considers a piezoelectric strip with a central crack subjected to combined remote tensile stress and electric displacement loading. 
The purpose of this example is to validate the proposed BBML formulation for finite piezoelectric crack problems and to examine the influences of electric crack-face conditions on the resulting fracture parameters. 
Since the impermeable, permeable, and semipermeable crack-face models have already been introduced in the preceding examples, only their influences are discussed here.

\begin{figure}[pos=htbp]
	\centering
	\includegraphics[scale=0.9]{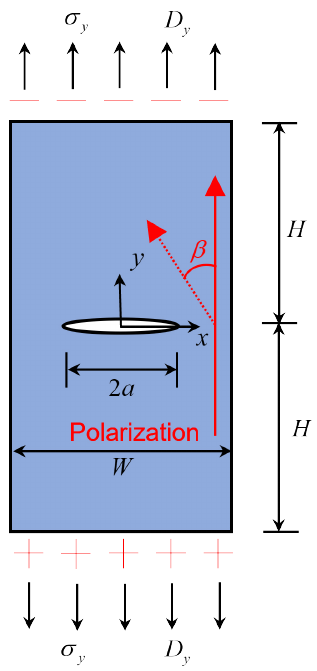}
	\caption{A piezoelectric strip with a central crack subjected to remote tensile stress $\sigma_y$ and electric displacement $D_y$.}
	\label{fig:CPT4_central_piezo_model}
\end{figure}

The geometry of the piezoelectric strip with a central crack is shown in Fig.~\ref{fig:CPT4_central_piezo_model}(a). 
The strip dimensions are $W$ in width and $H=1.5W$ in height.
A horizontal central crack of length $2a$ is located along the midline of the strip. 
The upper and lower boundaries are subjected to a uniform remote tensile stress $\sigma_y$ and a uniform electric displacement $D_y$. 
In the numerical implementation, the remote tensile stress is taken as the reference loading magnitude, with $\sigma_y=1$. 
Therefore, all fracture parameters are reported in normalized form with respect to $\sigma_y$. 
The normalized crack-length is varied as $2a/W=0.1,\;0.2,\;0.3,\;0.4,\;0.5,\;0.6$.

The material is chosen as PZT-5H, whose material constants are listed in Table~\ref{tab:piezo_constants}. Unless otherwise stated, the polarization direction is taken along the vertical direction, i.e., $\beta=0^\circ$. 

The combined electromechanical loading is characterized by the dimensionless electric displacement parameter
\begin{equation}
	\frac{D_y}{(e_{33}/c_{33})\sigma_y}.
\end{equation}
Four loading cases are considered, with 
$D_y/[(e_{33}/c_{33})\sigma_y]=0,\;1,\;2,\;3$.

The corresponding far-field electric fields are obtained from the linear piezoelectric constitutive equations for the uniform far-field state~\cite{wang2002piezoelectric}. 
For the PZT-5H material considered here, these four electric displacement loading levels correspond to
\begin{equation}
	E_y
	=
	-0.01574\sigma_y,\;
	-0.009848\sigma_y,\;
	-0.002156\sigma_y,\;
	0.005536\sigma_y ,
\end{equation}
respectively. 
Thus, the chosen range of loading covers cases in which the electric field takes either negative or positive values.

\paragraph{Impermeable and permeable crack-face conditions.}

\begin{figure}[pos=htbp]
	\centering
	\includegraphics[scale=0.9]{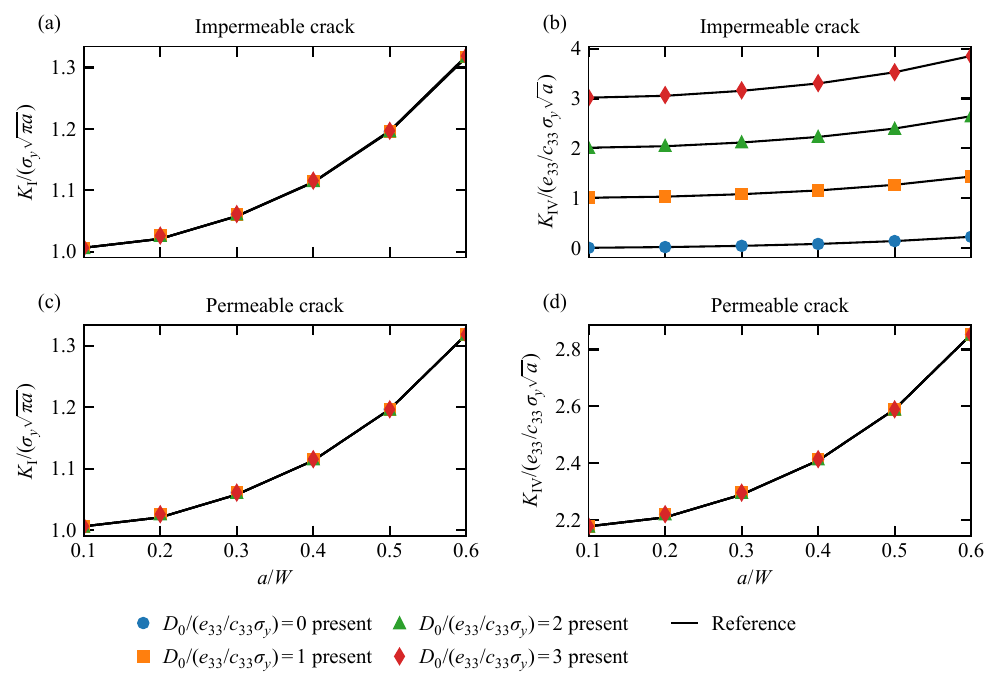}
	\caption{Normalized intensity factors of the piezoelectric strip with a central crack under impermeable and permeable crack-face conditions: 
		(a) Normalized Mode-I SIF for the impermeable crack, 
		(b) normalized EDIF for the impermeable crack, 
		(c) normalized Mode-I SIF for the permeable crack, and 
		(d) normalized EDIF for the permeable crack. The reference solutions are obtained from~\cite{wang2002piezoelectric}.}
	\label{fig:CPT4_central_piezo_validation}
\end{figure}

The impermeable and permeable crack-face conditions are considered as two limiting electric models. 
Figure~\ref{fig:CPT4_central_piezo_validation} compares the normalized Mode-I SIF $K_{\mathrm I}/(\sigma_y\sqrt{\pi a})$ and the normalized EDIF $K_{\mathrm{IV}}/[(e_{33}/c_{33})\sigma_y\sqrt{\pi a}]$ for both electrically impermeable and electrically permeable crack-faces.

The BBML results agree well with the reference data digitized from the published figures of Wang et al.~\cite{wang2002piezoelectric} for all considered crack-length ratios and electric displacement loading levels. This confirms that the proposed BBML method can accurately evaluate the coupled electromechanical fracture parameters in finite piezoelectric strips with a central crack.

As shown in Figs.~\ref{fig:CPT4_central_piezo_validation}(a) and (c), the normalized Mode-I SIF is only weakly affected by the applied electric displacement load. For all considered values of $D_y/[(e_{33}/c_{33})\sigma_y]$, the curves of $K_{\mathrm I}/(\sigma_y\sqrt{\pi a})$ almost overlap for both impermeable and permeable crack-face conditions. Thus, for the present finite strip with a central crack, the mechanical Mode-I SIF is mainly governed by the remote tensile stress and crack geometry.

In contrast, Figs.~\ref{fig:CPT4_central_piezo_validation}(b) and (d) show that the EDIF is strongly affected by the electric crack-face conditions. For the impermeable model, $K_{\mathrm{IV}}$ varies clearly with the applied electric displacement loading. 
Even when no external electric displacement is applied, i.e.,
\begin{equation}
	\frac{D_y}{(e_{33}/c_{33})\sigma_y}=0,
\end{equation}
a nonzero value of $K_{\mathrm{IV}}$ is obtained due to piezoelectric coupling. 
For the permeable model, however, $K_{\mathrm{IV}}$ is nearly independent of the externally applied electric displacement. 

\section{Conclusions}
\label{sec:summary}

This study presents a crack-adapted BBML framework for 2D crack
analysis in elastic and piezoelectric materials. The framework
combines BIEs with NNs and CTNNs, so that global boundary fields
and local crack-tip behavior are represented within a unified
boundary-based formulation.

In the single-domain formulation, the crack is represented through
ECODs. The DBIE is applied on the external boundary, when present,
and the TBIE is applied on one crack-face. COD-based CTNNs incorporate
the square-root near-tip behavior, allowing the SIFs and, for
piezoelectric cracks, the EDIF to be obtained from their leading
coefficients. The pressurized-hole benchmark supports the use of
S2-Quad. for evaluating boundary quantities on regular segments.

The framework is examined through elastic and piezoelectric
benchmarks involving straight, inclined, curved, and finite-domain
cracks under mechanical and electric loading. The computed CODs,
electric potential jumps, SIFs, and EDIFs agree well with the
corresponding analytical, semi-analytical, and published reference
solutions over the cases considered.

Mechanical contact and Coulomb friction are incorporated into
the training objective, enabling the crack-face state to be
determined during optimization. The results under compressive
and mixed loading capture the effects of crack closure and
frictional resistance to sliding. For piezoelectric cracks,
impermeable, permeable, and semipermeable electric crack-face
conditions are treated within the same formulation. The
numerical results show how these conditions, together with the
crack-medium permittivity, polarization direction, and applied
electromechanical loading, affect the fracture response.

Overall, the results demonstrate the applicability of the
boundary-only BBML--CTNN formulation to the elastic and
piezoelectric crack problems studied here, including cases with
coupled fields and nonlinear crack-face contact.

\begingroup
\renewcommand{\bibfont}{\fontsize{8pt}{9pt}\selectfont}
\setlength{\bibsep}{0pt}
\bibliographystyle{elsarticle-num}
\bibliography{references_cmame}
\endgroup
\end{document}